%% file: main.tex
\documentclass[letterpaper]{article}
\usepackage[T1]{fontenc}

\usepackage{geometry}
\usepackage{setspace}
\usepackage[style = chem-acs, articletitle=true]{biblatex}
\usepackage{float}
\newfloat{scheme}{htbp}{los}
\floatname{scheme}{Scheme}
\floatname{chart}{Chart}
\newfloat{graph}{htbp}{loh}
\usepackage{graphicx}
\usepackage{dcolumn}
\usepackage{bm}
\usepackage{braket}
\usepackage{xcolor}
\usepackage{xparse,xspace}
\usepackage[mathlines]{lineno}
\usepackage{amsmath,amssymb}
\usepackage{hyperref}
\usepackage{subfiles} 

\usepackage{authblk}
\author[1]{Yuming Shi}
\author[2]{Olivia A. Hull}
\author[1]{Aaron R. Altman}
\author[2]{Derek Vigil-Fowler}
\author[1,3]{Felipe H. da Jornada*}
\affil[1]{Department of Materials Science and Engineering, Stanford University, Stanford, CA 94305, USA}
\affil[2]{Materials, Chemical, and Computational Science Directorate, National Laboratory of the Rockies, Golden, CO 80401, USA}
\affil[3]{Stanford PULSE Institute, SLAC National Accelerator Laboratory, Menlo Park, CA 94025, USA}

\title{Diagonalization-Free, Sum-over-Bands $GW$ Calculations with Quasiquadratic Scaling}

\date{*Email: jornada@stanford.edu}
\date{\today}
             
\begin{document}
\doublespacing
\include{macro}
\maketitle

\begin{abstract}
We extend a mixed stochastic-deterministic approach to perform $GW$ calculations with quasiquadratic complexity without fully diagonalizing any reference Hamiltonian.
We express projectors onto high-energy subspaces of the Hamiltonian through Chebyshev-Jackson (CJ) polynomials. A spectral-weight rescaling allows one to approximate the overall Green's function from a single CJ expansion of only modest order ($k\sim1000$).
This approach yields a controllable error in quasiparticle energies, $\lesssim$ 50 meV, enabling large-scale GW calculations in $\mathcal{O}(N^2)$ starting from general Hamiltonians.
\end{abstract}

\maketitle

Many-body perturbation theory (MBPT) is a rigorous and systematic framework for calculating excited-state properties of materials~\cite{fetter2012quantum}. Within this framework, the \textit{ab initio} $GW$ approach has emerged as a particularly successful method for describing the electronic quasiparticle excitations of weakly to moderately correlated systems. Its most common implementation, the one-shot $G_0W_0$ calculation, is widely adopted for its accuracy and ability to be implemented in practical computational approaches~\cite{hedin1965new,hybertsen1986electron, onida2002electronic}, capturing quasiparticle band gaps, band dispersions, and lifetimes~\cite{van2015gw, van2017automation}. Furthermore, these calculations provide a crucial starting point for higher-order theories describing two- or many-body correlations~\cite{strinati1988application, rohlfing2000electron,reining2018gw}.
However, the computational cost of $G_0W_0$ is prohibitive for medium-sized and large systems.

The recently developed stochastic pseudoband (SPB) approximation~\cite{altman2024mixed} compresses the full Kohn-Sham spectrum into a small set of pseudobands -- effective states that more efficiently capture projectors onto high-energy parts of the Green's function.
Such an approach substantially reduces the computational cost of sum-over-bands contractions in MBPT calculations, while typically yielding $G_0W_0$ quasiparticle energy errors under 20\,meV and allowing for systematic convergence.
Nevertheless, constructing the SPBs -- just as performing a fully deterministic MBPT calculation -- requires the full diagonalization of a reference Hamiltonian, which scales cubically with system size and becomes the new computational and memory bottleneck of this approach~\cite{zhang2025advancing}.
Polynomial expansions of spectral projectors have long been used to avoid diagonalization in electronic-structure calculations, including in linear-scaling methods~\cite{goedecker1999linear} and Chebyshev-filtered subspace iteration~\cite{zhou2006self}, and, when applied to random vectors, to compute densities of states~\cite{wang1994calculating,silver1996kernel}, in stochastic DFT~\cite{baer2013self}, and to project onto occupied states in fully stochastic $GW$ formalisms~\cite{neuhauser2014breaking,nguyen2022gapped}.
Here, we introduce a diagonalization-free SPB approach based on the Chebyshev-Jackson expansion~\cite{silver1996kernel,weisse2006kernel,schofield2012spectrum}.
We demonstrate that, with a simple rescaling approach to approximately preserve the spectral weight of the approximated Green's function, the resulting Chebyshev-Jackson stochastic pseudoband (CJ-SPB) construction scales quadratically \rev{(and subquadratically with implicit matrix-vector products)} with system size and introduces small additional errors in quasiparticle energies, typically below 20\,meV.

This paper is organized as follows.
We first review the \textit{ab initio} $GW$ approach and the original SPB method to accelerate it, which we refer to hereafter as the diagonalization-based SPB (diag-SPB) approach.
We then introduce the CJ-SPB method, the main topic of this paper. We analyze the error introduced by the finite-order Chebyshev-Jackson expansion and introduce a spectral-weight rescaling procedure that improves its accuracy. Finally, we present results that validate the rescaling procedure and demonstrate the convergence, accuracy, and scaling of the CJ-SPB approach.

\textbf{\textit{Ab initio} $GW$ approach.}
We first review the traditional implementation of the \textit{ab initio} $GW$ approach in the deterministic, sum-over-bands approach. Starting from Kohn-Sham (KS) density-functional theory (DFT)~\cite{hohenberg1964inhomogeneous,kohn1965self}, the reference non-interacting electron states are taken as eigenstates of the KS Hamiltonian $H_0$,
\begin{equation}
    H_{0\vk}\ket{n\vk}=\epsilon_{n\vk}\ket{n\vk},
    \label{eqn:KS}
\end{equation}
where $n$ is a band index, $\vk$ is a wavevector, and $\ket{n\vk}$ and $\epsilon_{n\vk}$ are KS eigenstates and eigenvalues, respectively.
The corresponding noninteracting single-particle Green's function $G_0$ at 0\,K can be expressed in the Lehmann representation
\begin{equation}
    G_0(\omega)=\sum_{n\vk}\frac{\ket{n\vk}\bra{n\vk}}{\omega-\epsilon_{n\vk}\mp i\eta }=\sum_{\vk} G_{0\vk}(\omega),
    \label{eqn:IPGF}
\end{equation}
where $\eta \rightarrow 0^{+}$ and the negative (positive) sign corresponds to the energy $\epsilon_{n\vk}$ being below (above) the Fermi energy.

This Green's function serves as the fundamental building block for constructing other quantities of interest, such as the dielectric function and quasiparticle self-energy. 
An \textit{ab initio} $G_0W_0$ calculation is typically performed as a sequential process that involves three steps: computing the eigenstates $\{\ket{n\vk}\}$, evaluating the polarizability and dielectric matrices within the random-phase approximation (RPA), and finally computing the quasiparticle self-energy $\Sigma^{QP}$ within the $GW$ approximation.
Properly converging the dielectric function and self-energy requires obtaining enough KS states $\{\ket{n\vk}\}$ to accurately construct the Green's function in eq~\ref{eqn:IPGF}. Usually, this requires the full diagonalization of the KS Hamiltonian (eq~\ref{eqn:KS}), which scales as $\mathcal{O}(N^3)$, where $N$ is the size of the system/basis set.
The construction of the RPA polarizability matrix $\chi_{\vG\vG'}(\vq,\omega)$ in a plane-wave basis, where $\vG$ and $\vG'$ are reciprocal-lattice vectors, is often the most demanding step.
In the traditional implementation, its computational cost for a given wavevector $\vq$ and frequency $\omega$ is $\mathcal{O}(N^2N_vN_c)$, where $N_v$ ($N_c$) is the number of valence (conduction) states. As both $N_v$ and $N_c$ are proportional to the system size $N$, the overall complexity of the RPA calculation scales as $\mathcal{O}(N^4)$.
The evaluation of the $GW$ self-energy for a single state can be written in terms of a single sum over all (valence plus conduction) states and a double sum over the plane-wave indices, scaling as $\mathcal{O}(N^3\log{N})$.
Thus, the $\mathcal{O}(N^4)$ scaling typically quoted for $GW$ calculations severely restricts the application of conventional MBPT methods to relatively small systems~\cite{deslippe2012berkeleygw, govoni2015large, del2020accelerating}.

Several approaches have been developed to accelerate $GW$ calculations, including the elimination of explicit empty states via linear-response and resolvent techniques~\cite{giustino2010gw, umari2010gw, govoni2015large},
low-scaling space-time formulations that exploit locality and sparsity~\cite{liu2016cubic, wilhelm2018toward, kim2020complex},
stochastic sampling of $G$ and $W$~\cite{neuhauser2014breaking, vlvcek2018swift, romanova2020decomposition},
model expressions for the high-energy manifold~\cite{samsonidze2011simple, gao2016speeding, bruneval2008accurate, deslippe2013coulomb},
and the compression of the Kohn-Sham manifold into effective states using stochastic sampling~\cite{altman2024mixed} or action-based sampling~\cite{cigagna2024deterministic}.
These complementary approaches can substantially reduce the computational cost of $GW$ calculations and improve their asymptotic scaling, while offering different trade-offs among accuracy, efficiency, generality, and implementation effort. Here, we focus on the SPB method, which is general and simple to implement on top of sum-over-bands formalisms, while still offering significant speedups over traditional sum-over-bands $GW$ calculations with small and controllable errors~\cite{altman2024mixed}.

\textbf{Original SPB approach based on full diagonalization.} We first review the original formulation of the SPB approach, which is based on approximating $G_0$ directly. This starts by separating the entire KS spectrum into judiciously chosen \emph{energy slices}, and stochastically compressing all KS states in each slice into just a few (typically 2 or 3) SPBs. In practical calculations, one separates the energy spectrum into one \emph{protection window} \prot{} and $N_S$ energy slices $\{S\}_{S=1}^{N_S}$ outside of \prot{}.
The protection window typically covers single-particle states energetically close to the QP states that one is interested in computing (\textit{e.g.}, the valence-band maximum and conduction-band minimum). KS states $\ket{n\vk}$ inside \prot{} are treated in a traditional, deterministic fashion, giving a contribution to the Green's function
\begin{equation}
    G^\prot_{0}(\omega) = \sum_{n\in\prot} \frac{\ket{n}\bra{n}}{\omega-\epsilon_{n}\mp i\eta }. \label{eqn:Gprot}
\end{equation}
We drop the index $\vk$ for simplicity and focus the discussion on a single $\vk$ point.

KS states outside \prot{} fall into one of the various energy slices $S$. For such states, the original SPB approach relies on two key approximations to make the evaluation of $G_0$ efficient. First, within a slice $S$, the various poles $\epsilon_{n}$ are coalesced into an average energy $\bar{\epsilon}^S$.
We will explicitly define $\bar{\epsilon}^S$ later and, as we will discuss, this is typically a mild approximation that can be systematically improved as $N_S\to\infty$ (when each slice spans an infinitesimal energy range).
After averaging the poles in $S$, the contribution of slice $S$ to eq~\ref{eqn:IPGF} reduces to the evaluation of an \emph{$S$-subspace projector} $\sum_{n\in S} \ket{n}\bra{n}$. The second, and key, approximation of the SPB approach addresses this remaining bottleneck: this projector can be efficiently computed through stochastic sampling. Specifically, for each slice $S$, the explicit sum $n\in S$ (often involving $\sim$100 to over 10,000 states) is replaced by a much more compact sum of $N_\xi\approx 2$ or $3$ vectors, which are termed stochastic pseudobands (SPBs). Each SPB $\ket{\xi^S_i}$ is a stochastic linear combination of single-particle states inside the slice,
\begin{equation}
    \ket{\xi^S_i} = \frac{1}{\sqrt{N_\xi}}\sum_{n\in S}\alpha^S_{i,n}\ket{n},
    \label{eqn:diagSPB}
\end{equation}
where $N_\xi$ is the number of SPBs for each slice $S$, $1 \leq i \leq N_\xi$ labels the different SPBs within a slice $S$, and $\alpha^S_{i,n}$ are random phases defined as $\alpha^S_{i,n}=e^{2i\pi \theta^S_{i,n}}$, with $\theta^S_{i,n}$ drawn from the uniform distribution $U[0,1)$. Finally, one uses such SPBs to approximate each $S$-subspace projector, $\sum_{n\in S}\ket{n}\bra{n} \approx \sum^{N_\xi}_{i=1}\ket{\xi^S_i}\bra{\xi^S_i}$. This approximation is a stochastic resolution of the identity operator~\cite{neuhauser2014breaking}, which becomes exact as $N_\xi\to\infty$.

We now address the average pole energies $\bar{\epsilon}^S$. In the original SPB approach~\cite{altman2024mixed}, they were defined as the average of the individual KS eigenvalues belonging to a given slice $S$, and were the same for all SPB indices $i$. Here, we use a slightly different definition, wherein the average pole energy is the expectation value of the KS Hamiltonian over the $i$th SPB,
\begin{equation}
\bar{\epsilon}^S_i \equiv \braket{\xi^S_i|H_0|\xi^S_i}/\braket{\xi^S_i|\xi^S_i}.
\label{eqn:approx_pole}
\end{equation}
Both definitions give vanishingly small errors as $N_S\to\infty$.

\begin{figure}
\centering
\includegraphics[width=\singlefig]{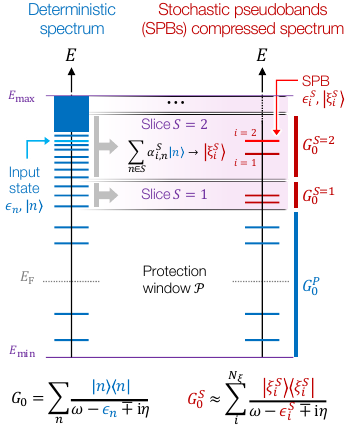}
\caption{\label{fig1:SPB} Schematic representation of the stochastic pseudobands (SPB) compression of the noninteracting Green's function. \textbf{Left}: deterministic spectrum obtained from diagonalizing the Kohn-Sham (KS) Hamiltonian, where each single-particle state $\ket{n}$ (blue) with energy $\epsilon_n$ contributes a pole to $G_0(\omega)$. \textbf{Right}: corresponding compressed spectrum associated with the SPB approach. States inside the protection window \prot{} (\textit{e.g.}, near the Fermi level $E_{\rm F}$) are treated deterministically ($G^\prot_0$, blue), while the remaining spectrum up to $E_{\rm max}$ is partitioned into $N_S$ slices; all KS states $n \in S$ in a slice $S$ are replaced by $N_\xi$ pseudobands $\{\ket{\xi^S_i}\}_{i=1}^{N_\xi}$ (red), each with a single effective pole $\bar{\epsilon}^S_i$. \textbf{Bottom}: deterministic spectral representation for $G^S_0$ (left) and its approximate form within the SPB approach for a slice $S$ (right).}
\end{figure}

Combining the expression for the average poles in eq~\ref{eqn:approx_pole} and the approximate $S$-subspace projector in terms of the SPBs defined in eq~\ref{eqn:diagSPB}, the contribution to the noninteracting single-particle Green's function from a slice $S$ is approximated as
\begin{equation}
    G^{S}_{0}(\omega) \equiv \sum_{i=1}^{N_\xi} \frac{\ket{\xi^S_{i}}\bra{\xi^S_{i}}}{\omega-
    \bar{\epsilon}^S_{i}\mp i\eta}.\label{eqn:SPBGS}
\end{equation}
Finally, the total noninteracting Green's function is approximated as $G_{0} \approx G^\prot_{0} + \sum_S G^S_{0}$. Figure~\ref{fig1:SPB} illustrates the SPB compression.

When applied to $GW$ calculations, the SPB approach can lower the computational complexity for evaluating the noninteracting polarizability from quartic to quadratic in system size, with well-controlled errors ($\sim20\meV$ for the quasiparticle band gap)~\cite{altman2024mixed}. \rev{In short, constructing the non-interacting polarizability matrix at a fixed wavevector and frequency costs $\mathcal{O}(N_G^2N_vN_c)$, where $N_G$ is the number of plane-wave basis functions to describe the response matrix. Compressing the valence- and conduction-band subspaces replaces $N_v$ and $N_c$ with the number of SPBs within each subspace. Since the number of SPBs does not scale with system size, one obtains an overall $\mathcal{O}(N_G^2)$ scaling \cite{altman2024mixed}.} However, the construction of SPBs from eq~\ref{eqn:diagSPB} involves linear combinations of all the single-particle states, which requires the full diagonalization of the KS Hamiltonian. The diagonalization procedure scales as $\mathcal{O}(N^3)$, may involve significant memory requirements, and becomes the bottleneck of the original SPB-$GW$ workflow. We refer to eq~\ref{eqn:diagSPB} and this original approach, more generally, as \textit{diag-SPB}.

\textbf{SPB based on Chebyshev expansion.} We now present our approach to circumvent the diagonalization bottleneck in the diag-SPB approach, which requires us to re-express each SPB $\ket{\xi^S_i}$ in a way that does not depend on explicit KS eigenstates $\ket{n}$. For that, we first write $\ket{\xi^S_i}$ as the action of the $S$-subspace projection operator $f_S(H_0) = \sum_{n\in S}\ket{n}\bra{n}$ on a stochastic sampling vector $\ket{x_{0,i}} = \sum_{n}\alpha_{i,n}\ket{n}$. In the eigenbasis of $H_0$, the matrix function $f_S(H_0)$ can be expressed via a scalar filter $f_S(\omega)$ acting on the energy spectrum, $f_S(H_0) = \sum_n f_S(\epsilon_n) \ket{n}\bra{n}$, where $f_S(\omega)=1$ if $\omega$ belongs to the energy slice $S$, and $0$ otherwise. Up to this point, this re-expression of the SPBs is equivalent to eq~\ref{eqn:diagSPB},
\begin{equation}
    \ket{\xi^S_{i}}=\frac{1}{\sqrt{N_\xi}}\sum_{n\in S}\alpha^S_{i,n}\ket{n}=\frac{1}{\sqrt{N_\xi}}\sum_{n\in S}\ket{n}\braket{n|x_{0,i}}=\frac{1}{\sqrt{N_\xi}}f_S(H_0)\ket{x_{0,i}}.
    \label{eqn:SPB}
\end{equation}
Notably, eq~\ref{eqn:SPB} still depends explicitly on the single-particle states $\ket{n}$ to construct both the projection operators and the initial stochastic sampling vectors, so it still requires, at this point, the diagonalization of $H_0$. 

To proceed, we approximate $f_S$ with a truncated Chebyshev-Jackson polynomial expansion of order $k$, denoted as $f_S^k$~\cite{silver1996kernel,weisse2006kernel,schofield2012spectrum}. This Chebyshev expansion, together with the associated numerical considerations, constitutes the main advance of the present work. Explicitly,
\begin{equation}
\begin{aligned}
    f_S(H_0)\ket{x_{0,i}} &\approx f^k_S(H_0) \ket{x_{0,i}} = \sum^k_{j=0} g^k_j c^S_j \ket{x_{j,i}}\\
    \ket{x_{j,i}} &\equiv T_j(H_0') \ket{x_{0,i}}
\end{aligned}
\label{eqn:CJ}
\end{equation}
where $c^S_j$ are the Chebyshev expansion coefficients for the (scalar) spectral filter $f_S(\omega)$, $g^k_j$ are the Jackson kernel coefficients, $T_j(x)=\cos(j\arccos x)$ are the Chebyshev polynomials of the first kind, and $H_0'$ is the reference Hamiltonian $H_0$ rescaled to the $[-1,1]$ spectral range, as we detail in the ``Numerical implementation'' section. We also identify the sampling vector $\ket{x_{0,i}}$ as the 0th Chebyshev vector for the $i$th SPB.
The forms of $c^S_j$ and $g^k_j$ can be found in Refs.~\cite{weisse2006kernel, schofield2012spectrum} and are reproduced in the SI.

\begin{figure}
\centering
\includegraphics[width=\singlefig]{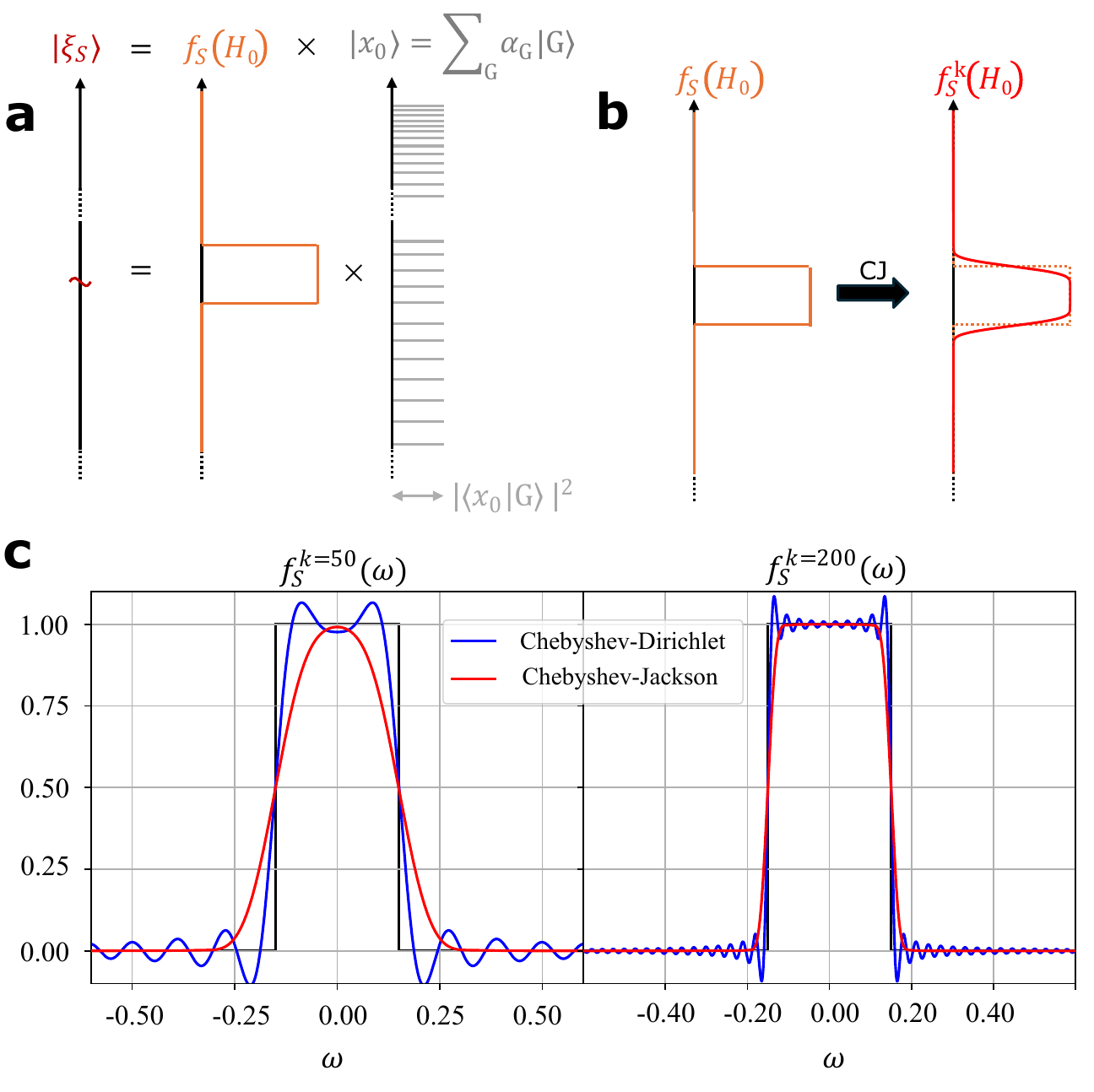}
\caption{\label{fig2} Illustration of the CJ-SPB approach. \textbf{a}: Rewriting the stochastic pseudoband (SPB) $\ket{\xi^S}$ as an $S$-subspace projection operator $f_S(H_0)$ applied to the stochastic sampling vector $\ket{x_0}=\sum_G\alpha_G\ket{G}$; the gray bars indicate the weights of $\ket{x_0}$, which is sampled uniformly on the plane-wave basis. \textbf{b}: Approximating the exact step function $f_S(H_0)$ by a finite-order-$k$ Chebyshev-Jackson expansion $f^k_S(H_0)$, which is broadened and leaks into neighboring slices. \textbf{c}: Chebyshev-Dirichlet (blue) and Chebyshev-Jackson (red) approximations to a slice step function (black) on the rescaled energy axis, for expansion orders $k=50$ (left) and $k=200$ (right). The Jackson kernel suppresses the Gibbs oscillations of the Dirichlet kernel at the cost of additional broadening.
}
\end{figure}

An important observation is that the construction of the $j$th Chebyshev vector $\ket{x_{j,i}} = T_j(H_0')\ket{x_{0,i}}$ is independent of the slice $S$. Hence, one can evaluate all $k+1$ Chebyshev vectors $\ket{x_{j,i}}$ through the standard three-term Chebyshev recurrence, which involves only matrix-vector operations, $\ket{x_{j,i}} = 2 H_0' \ket{x_{j-1,i}} - \ket{x_{j-2,i}}$, and also project out the states in the protection window from the resulting Chebyshev vectors (see SI). Although this recurrence is the most computationally expensive part of eq~\ref{eqn:CJ}, a single expansion can be used for all slices simultaneously. 
\rev{This reduces the computational cost by a factor of $\sim N_S$ relative to evaluating a separate CJ expansion for each slice $S$, \textit{e.g.}, with a Clenshaw recurrence formula.}
We refer to the construction of the SPBs through eqs~\ref{eqn:SPB} and~\ref{eqn:CJ}, together with suitable approximations for $\ket{x_{0,i}}$ that will be discussed later, as the \textit{CJ-SPB} approach. Figures~\ref{fig2}\textbf{a} and \textbf{b} summarize the projection reformulation and the CJ approximation.

Truncating the CJ expansion at a finite order has important consequences~\cite{weisse2006kernel}. First, for any finite order-$k$ truncation, $f^k_S(H_0)$ is an \emph{approximate} spectral filter that is broadened relative to the ideal filter. Some of its spectral weight will leak outside the original energy domain for slice $S$ (see Figure~\ref{fig2}\textbf{b} and \textbf{c}). Second, similarly to Fourier expansions, a naive hard truncation of a Chebyshev expansion (known as a Chebyshev-Dirichlet expansion, obtained by setting $g^k_j=1$ for $j\le k$ and $0$ otherwise) yields Gibbs oscillations and hence the undesirable feature that $f^k_S$ may be negative. The Jackson kernel used in the CJ expansion reduces Gibbs oscillations but increases spectral leakage. Critically, we find that SPBs obtained directly from such leaky filters poorly approximate the Green's function, as we now discuss.

Starting from eq~\ref{eqn:SPBGS} and replacing each SPB with its CJ approximation, $\ket{\tilde{\xi}^S_{i}}\equiv\frac{1}{\sqrt{N_\xi}}f_S^k(H_0)\ket{x_{0,i}}$, we observe that $G^S_0$ involves projectors of the form $f^{k}_S(H_0) \ket{x_{0,i}}\bra{x_{0,i}}f^{k}_S(H_0)$. Clearly, a finite $k$-order expansion of the filter function $f_S$ will introduce an error in the spectral weight $\frac{1}{\pi} \int d\omega\,\mathrm{Tr}\,\mathrm{Im}G_0^S(\omega)$ proportional to $\sum_{n} [|f^{k}_S(\epsilon_n)|^2 - f_S(\epsilon_n)]$. This error can be estimated from the deviation in the squared ($L^2$) norm of the spectral filter $f_S$ with respect to its $k$-order expansion, $\int dx \; (|f_S(x)|^2-|f^k_S(x)|^2)$. Unfortunately, this deviation decays rather slowly with the order $k$ of the CJ expansion, as $\mathcal{O}(1/k)$ (see SI). On the other hand, traditional finite-order Chebyshev-Jackson expansions preserve the overall \emph{integral} of the filter, that is, $\int dx f_S(x) \approx \int dx f^k_S(x)$, typically to within $\mathcal{O}(1/k^2)$ (see SI). Intuitively, a finite-order CJ expansion broadens the filter, so a sizable portion of it takes values well below $1$. If its integral is approximately conserved, then its squared $L^2$ norm must be considerably smaller (see Figure~\ref{fig2}\textbf{c}, red curves).

\begin{figure}
\centering
\includegraphics[width=\singlefig]{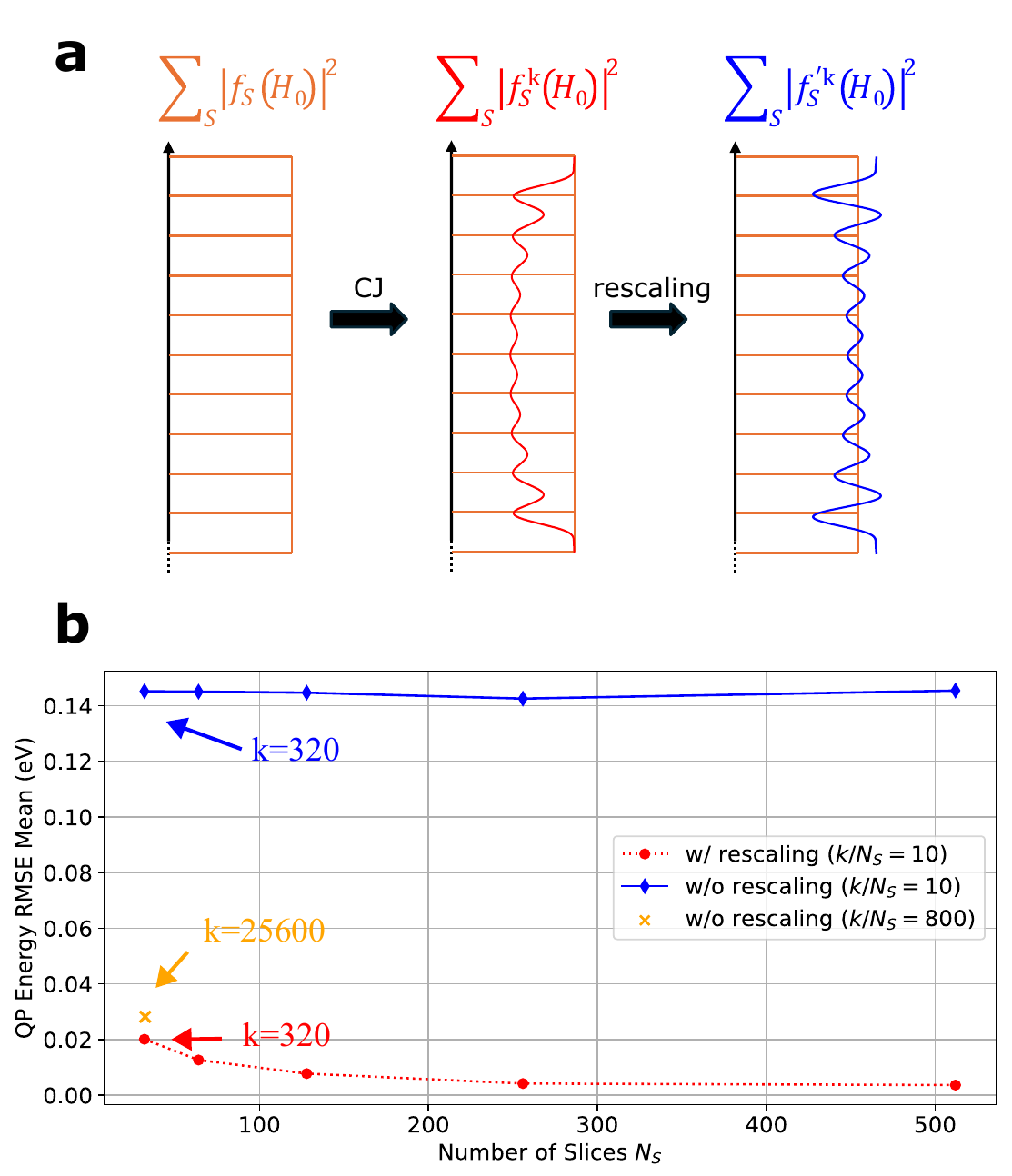}
\caption{\label{fig3} Spectral-weight rescaling procedure to correct the spectral weight lost to leakage in our Chebyshev-Jackson (CJ) stochastic pseudobands (CJ-SPB) approach. \textbf{a}: Schematic of the spectral-weight rescaling procedure described in eq~\ref{eqn:rescaling}. Orange: sum of squared exact spectral filters (repeated in all panels as a reference); red: sum of squared CJ-approximated spectral filters; blue: sum of squared rescaled CJ-approximated spectral filters. \textbf{b}: Root-mean-square error (RMSE) of relative QP energies in ZnO using CJ-SPB with (red) and without (blue) the spectral-weight rescaling procedure, with $k=10 N_S$. The error is defined with respect to fully deterministic calculations. The orange cross represents a single calculation with $N_S=32$ without the rescaling procedure but with $k=800 N_S$, \textit{i.e.}, a much larger CJ expansion order $k=25\,600$.}
\end{figure}

A noteworthy property involving the filter operators is that their sum equals the identity, $\sum_S f^k_S(H_0) = I$, which holds for exact and finite-order CJ expansions -- \textit{i.e.}, the sum of the spectral weights leaking out of each slice is exactly compensated by the spectral weight leaking into each slice. But as we argued above, this does not imply that the sum over all \emph{projectors} constructed through \emph{outer products} of SPBs equals the identity operator; that is, $\sum_S |f^k_S(H_0)|^2 \ne I$ in general for a finite $k$-order expansion.

While one could increase the expansion order $k$ to directly reduce the leakage and improve the quality of the projection operator, one needs a large $k$ to obtain small-enough errors for physical observables such as QP energies, as we will show later. Hence, based on the above discussion, we introduce a simple \emph{spectral-weight rescaling procedure}, by which we renormalize each SPB using a more accurate estimator for the spectral weight in each slice $S$.
Specifically, we take the SPBs $\ket{\tilde{\xi}^S_i}$ obtained directly from the CJ expansion in eq~\ref{eqn:CJ} and rescale them as
\begin{equation}
    \ket{\xi^{S}_i} = \left[\frac{n_S}{N_\xi\braket{\tilde{\xi}^{S}_i|\tilde{\xi}^{S}_i}}\right]^{1/2}\ket{\tilde{\xi}^{S}_i},
    \label{eqn:rescaling}
\end{equation}
where $n_S \equiv \frac{1}{\sqrt{N_\xi}}\sum^{N_\xi}_{i=1}\braket{x_{0,i}|\tilde{\xi}^{S}_i}$ is an estimator for the number of bands in slice $S$. \rev{While $n_{S}$ scales linearly with the CJ filter, the norm of an unrescaled SPB scales with the filter squared. Because the CJ filters of all slices sum to one on the unprotected subspace, the sum of $n_{S}$ over all slices does not depend on the expansion order $k$ (for fixed sampling vectors). Equation~\ref{eqn:rescaling} rescales each slice so that its total SPB weight equals $n_{S}$.} Figure~\ref{fig3}\textbf{a} schematically illustrates this spectral-weight rescaling procedure.

Finally, we discuss a practical approach to determine $k$. A finite CJ expansion of order $k$ broadens an impulse signal by $\sigma_k\sim1/k$ at the center of the domain and by $\sim1/k^{3/2}$ towards the extrema~\cite{weisse2006kernel}. The smallest energy feature we need to resolve in our CJ-SPB approach scales asymptotically as $\Delta E\sim1/N_S$. Hence, to guarantee a fixed resolving power of our spectral filters, it suffices to fix the ratio $\Delta E/\sigma_k\sim k/N_S$ (see SI for a complementary derivation). Practically, this implies that one can treat $N_S$ as the only free parameter and accordingly rescale $k$ proportionally to $N_S$. 
We expect this approach to be a \emph{conservative} protocol to achieve convergence, since near the extremal points of the spectrum (including at the lowest-energy part, which should more strongly influence errors of our approximation), the broadening associated with a finite CJ expansion decays faster than $1/k$. Altogether, as long as one finds a reasonable ratio $k/N_S$ that works across a set of materials, our CJ-SPB approach should introduce no additional parameters relative to the existing diag-SPB approach while affording significant SPB-construction speedups. We show in the ``Results'' section that a single ratio, $k/N_S=10$, works for all systems we study.

\textbf{Numerical implementation.}
Here, we summarize the key points to implement the CJ-based SPB construction in practice. We implement the CJ-SPB method within the BerkeleyGW software package~\cite{deslippe2012berkeleygw}. We perform the KS calculations in Quantum ESPRESSO~\cite{giannozzi2017advanced} using the Perdew-Burke-Ernzerhof functional~\cite{perdew1996generalized}, and the $G_0W_0$ calculations in BerkeleyGW using the Hybertsen-Louie generalized plasmon pole model~\cite{hybertsen1986electron}. The Ag nanoparticle geometries come from ref.~\cite{simmerman2026giant}. 
The construction of the CJ expansion is as follows. 
First, we rescale the KS Hamiltonian matrix $H_0$ as
$H'_0 = \left(H_0 - c_H\right)/w_H$, where $c_H=\left(E_{\rm min}+E_{\rm max}\right)/2$ and $w_H=\left(E_{\rm max}-E_{\rm min}\right)/\left(2-\delta\right)$. $E_{\rm min}$ and $E_{\rm max}$ are the smallest eigenvalue outside the protection window $\prot$ and the largest estimated eigenvalue of $H_0$, respectively.
We obtain $E_{\rm min}$ from the DFT calculation and estimate $E_{\rm max}$ either as slightly larger than the wavefunction cutoff energy or with a Lanczos method~\cite{lanczos1950iteration}. We set $\delta=0.01$ as a small relative dilation of the overall spectral range of the Hamiltonian to ensure that states outside the protection window are mapped strictly inside the interval $[-1, 1]$ on which the Chebyshev expansion is defined. 

We construct the Chebyshev vectors $\ket{x_{j,i}}$ iteratively.
During the construction, we project out the protected states, since their energies lie outside the $(-1, 1)$ spectral range of the transformed Hamiltonian (see SI).
SPBs from different slices share the same set of Chebyshev vectors $\ket{x_{j,i}}$; thus, for a given $k$, the cost of their construction is independent of the number of slices $N_S$. 
The construction of $N_\xi$ SPBs on $N_S$ slices with a $k$-order CJ expansion scales as $\mathcal{O}(N_\xi k N^2)$ with dense matrix-vector multiplications, or as $\mathcal{O}(N_\xi k N)$ with sparse/implicit matrix-vector operations, as commonly implemented for semi-local functionals~\cite{wang1994calculating}, where $N$ is the size of the Hamiltonian (the number of plane-wave basis vectors in our calculations). 
\rev{Because we accumulate the contribution of each Chebyshev vector to all SPBs on the fly, only the $N_S N_\xi$ SPBs, the $N_\mathcal{P}$ protected states, and a few recurrence vectors per sampling vector need to be stored. With a dense matvec, the memory is nevertheless dominated by the storage of the Hamiltonian, which scales as $\mathcal{O}(N^2)$. While this has the same asymptotic scaling as a full diagonalization, it avoids storing the $N\times N$ eigenvector matrix required to construct diag-SPBs, as well as the eigensolver workspace, reducing the memory footprint by a factor of three to five, and affording much larger parallelization. With an implicit matvec, as in plane-wave DFT codes, the Hamiltonian need not be stored, and the memory reduces to $\mathcal{O}[(N_S N_\xi + N_\mathcal{P})N]$, comparable to what the DFT and $GW$ calculations must already store (see SI).}

In summary, the CJ-SPB construction consists of the following steps. From DFT calculations, we obtain the states in the protection window (usually a few more than all the valence states)~\cite{altman2024mixed}. We define slices whose widths increase with energy, following the diag-SPB approach (see ref.~\cite{altman2024mixed} and the SI). We then construct each sampling vector directly on the plane-wave basis, $\ket{x_{0,i}}\approx \sum_{\vG} \alpha_{i\vG}\ket{\vG}$. Finally, we obtain the SPBs from eqs~\ref{eqn:CJ} and~\ref{eqn:rescaling}, and their pole energies from eq~\ref{eqn:approx_pole}. While in principle it could be advantageous to initialize the sampling vectors differently (\textit{e.g.}, from eigenstates of an auxiliary Hamiltonian with a smaller energy cutoff), we observed little practical benefit from such strategies (see SI).

\textbf{Results.}
We now discuss the accuracy and computational performance of our CJ-based SPB approach.
\rev{Figure~\ref{fig3}\textbf{b} shows the effect of the spectral-weight rescaling procedure (eq~\ref{eqn:rescaling}) in wurtzite ZnO, a challenging material for sum-over-bands $GW$ calculations because its QP band gap converges very slowly with the number of unoccupied states~\cite{stankovski2011g,friedrich2011band,del2019static,rangel2020reproducibility}. Our goal here is not to determine the parameters needed to reproduce the experimental QP band gap of ZnO, but to assess the effect of the SPB compression. Accordingly, we use the same parameters (Hybertsen-Louie plasmon-pole model, pseudopotentials from the SG15 library~\cite{schlipf2015optimization, scherpelz2016implementation}, \textit{etc.}) for both the fully deterministic and the SPB-compressed calculations.}
We compute the root-mean-square error (RMSE) of relative QP energies across different $\vk$ points and band indices $n$ with respect to a deterministic calculation. Specifically, we take the root mean square over all relative QP energy differences, $\left\{(E^{\rm SPB}_{n\vk}-E^{\rm SPB}_{n'\vk'}) - (E^{\rm det}_{n\vk}-E^{\rm det}_{n'\vk'})\right\}_{n\vk,n'\vk'}$, where $E^{\rm det}$ denotes the fully deterministic (no-SPB) $G_0W_0$ reference. We perform six numerical experiments with independent stochastic realizations for each set of parameters to obtain the statistical distribution of our stochastic procedure. Additional details are provided in the SI.

Our results show the critical role of the spectral-weight rescaling approach: it can easily reduce the error in the QP energies by over an order of magnitude at virtually no additional computational cost (Figure~\ref{fig3}\textbf{b}). Specifically, we perform several numerical experiments with a number of slices $N_S$ ranging from 32 to 512, with and without the rescaling procedure. We fix the ratio $k/N_S=10$. We also include one additional calculation without the rescaling procedure and with a much larger ratio $k/N_S=800$.

When we include the spectral-weight rescaling procedure, we easily obtain QP energy RMSEs $\lesssim 20$\,meV with respect to reference, \emph{deterministic} $GW$ calculations, and, as expected, the errors systematically decrease with increasing $N_S$. On the other hand, without the rescaling procedure and for a fixed ratio $k/N_S$, the errors can surpass 100\,meV and, critically, they do \emph{not} decrease with increasing $N_S$. This behavior follows from our earlier discussion: the spectral weight is poorly captured by an SPB computed directly with a finite-order CJ filter, since the error in the squared $L^2$ norm of each filter decays slowly, as $\sim1/k$. As the slice widths shrink as $\sim1/N_S$, the fraction of spectral weight lost in each slice scales as $\sim N_S/k$, and so it remains roughly constant for a fixed ratio $k/N_S$ (see SI). Hence, increasing $N_S$ alone does not remove this error.
To confirm that this result is due to the spectral leakage, we perform an additional calculation without the rescaling and restricted to $N_S=32$ slices, but now employing a much larger CJ expansion order of $k=25\,600$. As expected, the error decreases markedly from about $90$ down to $30$~meV. Still, this is larger than the $\sim20$~meV error obtained with a much smaller CJ expansion order of $k=320$ that includes the spectral-weight rescaling procedure -- and which is 80 times faster. Additional discussion about errors and the rescaling procedure is included in the SI. From this point on, we will always include the rescaling procedure in our results.

\begin{figure}
\centering
\includegraphics[width=\singlefig]{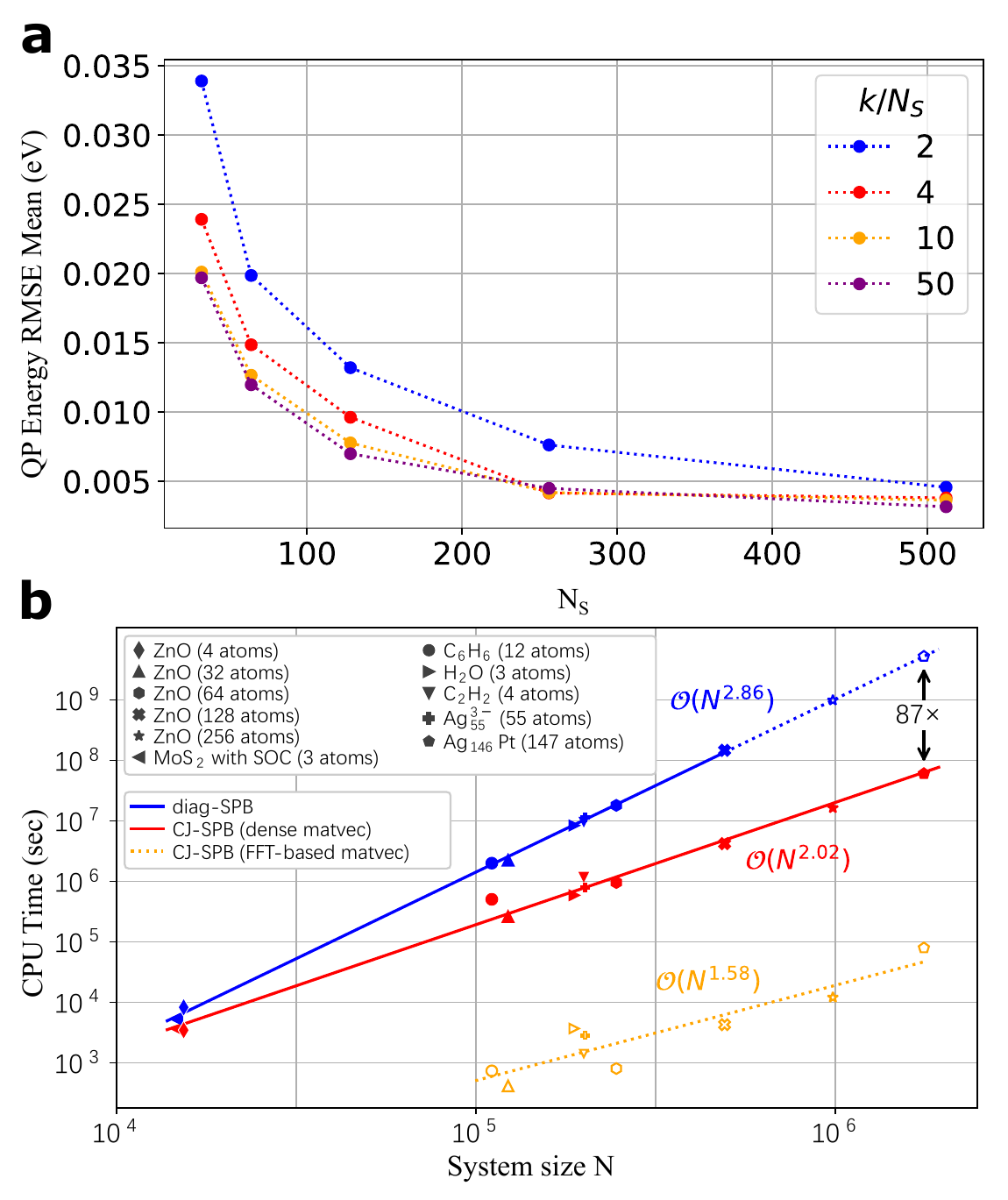}
\caption{\label{fig4} Accuracy and performance of the Chebyshev-Jackson stochastic pseudobands (CJ-SPB) approach. \textbf{a}: RMSE of relative QP energies in ZnO (defined as in Figure~\ref{fig3}\textbf{b}) as a function of $N_S$ for different ratios $k/N_S$, averaged over six stochastic realizations. 
\rev{\textbf{b}: Time scaling of the SPB-construction cost for full diagonalization (diag-SPB, blue), CJ-SPB with dense matrix-vector products (matvec, red), and CJ-SPB with FFT-based matvec (orange). Marker shapes denote the systems: a series of wurtzite ZnO supercells ($1\times1\times1$, $2\times2\times2$, $2\times2\times4$, $2\times4\times4$, and $4\times4\times4$, with 4 to 256 atoms), monolayer MoS$_2$ with SOC, C$_6$H$_6$, H$_2$O, C$_2$H$_2$, Ag$_{55}^{3-}$, and Ag$_{146}$Pt; their numbers of atoms are given in the legend. System size $N$ is the number of plane-wave basis vectors, which is set by the cell volume and wavefunction cutoff (Table S2) rather than by the number of atoms. Hollow symbols denote extrapolated (diag-SPB) or estimated (FFT-based) times. We estimate the FFT-based times using the corresponding matrix-vector operation timing reported by \textit{Quantum ESPRESSO}~\cite{giannozzi2017advanced} as a proxy. For all systems, we use $N_S = 256$, $N_\xi = 3$, and $k/N_S = 10$. We performed the calculations on the Perlmutter and Frontier supercomputers; absolute times depend on the hardware architecture.}
}
\end{figure}

Next, having established the importance of the spectral-weight rescaling procedure, we investigate how the relative QP energy RMSE on ZnO varies with both $N_S$ and CJ expansion order $k$ (Figure~\ref{fig4}\textbf{a}), always including the rescaling treatment.
First, we observe that even loose convergence parameters, $N_S=32$ and $k=2N_S$, result in a small error of about 35\,meV.
Starting from these parameters and increasing the ratio $k/N_S$ while keeping $N_S=32$, the error systematically improves from about 35 down to 20\,meV when $k=10N_S$, with negligible improvement for $k/N_S>10$. Therefore, we can naively ascribe an error of $\sim15$\,meV stemming only from the finite CJ expansion order for the calculation with $k=2N_S$ and $N_S=32$.

Meanwhile, if we start from $N_S=32$ and $k=2N_S$, but now increase $N_S$ while fixing the ratio $k/N_S=2$, the error decreases systematically and drops below 5\,meV for $N_S=512$. That is, the error of $\sim5$\,meV obtained with $N_S=512$ and $k=2N_S$ is smaller than that of $\sim15$\,meV we ascribed to the finite CJ expansion. This illustrates that our proposed approach -- treating $N_S$ as the only free convergence parameter while increasing $k$ with a constant ratio $k/N_S$ -- is a conservative protocol to converge CJ-SPB calculations. Other convergence parameters, such as the number of SPBs per slice $N_\xi$, behave similarly in our CJ-SPB approach as in the previous diag-SPB implementation~\cite{altman2024mixed}, with $N_\xi=2$ or $3$ sufficing for the systems studied. Accordingly, additional discussion regarding $N_\xi$ is restricted to the SI.

We now discuss the computational performance of the CJ-SPB approach. Previous work on diag-SPB has already shown the efficiency and time scaling of RPA using SPB compared with a direct sum over the KS states~\cite{altman2024mixed}, and how the SPB approach can achieve a quadratic scaling for computing the noninteracting polarizability given a fully diagonalized KS Hamiltonian. Hence, we restrict our discussion to the computational performance for constructing SPBs using the CJ-SPB approach.
We benchmark the SPB construction on different systems with varying dimensionality and screening response (Figure~\ref{fig4}\textbf{b}), \rev{including the systems we discuss later in Table~\ref{tbl1} and a series of ZnO supercells with 4 to 256 atoms}.
In our current implementation, we explicitly store the KS Hamiltonian as a dense matrix and utilize a dense matrix-vector multiplication (matvec) to implement eq~\ref{eqn:CJ}. While this allows us to perform our CJ construction starting from arbitrary single-particle Hamiltonians, all our tests employ semi-local exchange-correlation functionals, for which specialized matvec implementations would trivially improve our timings.

Figure~\ref{fig4}\textbf{b} shows that the construction time for CJ-SPB with dense matvec scales as $\mathcal{O}(N^2)$, as expected. For an Ag$_{146}$Pt nanoparticle (the rightmost point in Figure~\ref{fig4}\textbf{b}, $N\sim2\times10^6$), which we could only treat with the CJ-SPB approach, we extrapolate the diagonalization-based construction time and project an $\sim$87-fold SPB-construction speedup for CJ-SPB over diag-SPB. Specifically, we project the required resources to drop from $\sim$1000 nodes for $25$ hours to $\sim$150 nodes for $2$ hours, bringing such a large-scale calculation within reach even using a dense matvec implementation.
We also reiterate that the CJ-SPB construction can be further accelerated using an implicit matvec operation for semi-local exchange-correlation functionals.
To demonstrate the additional speedup one may straightforwardly obtain, we estimate the time for an FFT-based matvec from the corresponding time in \textit{Quantum ESPRESSO}~\cite{giannozzi2017advanced}, and report our estimated CJ-SPB times as the orange symbols in Figure~\ref{fig4}\textbf{b}. We estimate that an FFT-based matvec can yield an additional speedup of 2 to 3 \emph{orders of magnitude}.

\rev{Finally, we compare the accuracy of the QP band gaps obtained for different types of systems in Table~\ref{tbl1}. Rather than sampling many chemically similar systems, we selected systems that challenge the SPB approach in qualitatively different ways: small molecules in large supercells, which have weak screening and require very large numbers of unoccupied states because of the vacuum region; a bulk semiconductor with localized semicore $d$ states whose QP gap converges notoriously slowly with the number of bands (ZnO); a 2D semiconductor with spin-orbit coupling (SOC) and anisotropic screening (monolayer MoS$_2$)~\cite{qiu2013optical}; and a plasmonic metal nanoparticle with strong and spatially heterogeneous screening (Ag$_{55}^{3-}$)~\cite{simmerman2026giant}.}
The goal of this exercise is to show that, with a single set of slightly conservative but practical parameters -- $N_S=256$, $k/N_S=10$, and $N_\xi=3$ -- we obtain QP gaps that are always within 30\,meV of those obtained from the fully deterministic calculation, and which typically incur negligible additional errors relative to the diag-SPB construction. Except for Ag$_{55}^{3-}$, \rev{these systems were small enough to compute a fully deterministic reference gap at the same numerical settings.} Hence, the modest SPB-construction speedups we report here, ranging from $1.4$ to $14$, merely reflect that these Hamiltonians are small enough (\textit{e.g.}, $N=14{,}818$ for monolayer MoS$_2$) to be easily diagonalized -- which is clearly not the case for the large systems reported in Figure~\ref{fig4}\textbf{b}. Nevertheless, even for the smallest Hamiltonians, the CJ-based construction is still slightly more efficient than the diagonalization-based approach and adds no additional error for the three smallest systems we report.

\begin{table}[ht]
\centering
\renewcommand{\arraystretch}{1.2}
\setlength{\tabcolsep}{8pt}
\begin{tabular}{c r r c c r}
\hline\hline
\multicolumn{1}{c}{System} &
\multicolumn{1}{c}{$N$} &
\multicolumn{3}{c}{Band gap (eV)} &
\multicolumn{1}{c}{\shortstack{SPB construction\\speedup}} \\
\cline{3-5}
 & & \shortstack{fully\\det.} & diag-SPB & CJ-SPB &  \\
\hline
\rev{ZnO}     & \rev{15{,}398} & \rev{2.795} & \shortstack{\rev{2.791}\\\footnotesize\rev{(0.003)}}  & \shortstack{\rev{2.803}\\\footnotesize\rev{(0.008)}}  & 2 \\
C$_2$H$_2$     & 199{,}491 & 13.932 & \shortstack{13.921\\\footnotesize(0.011)}  & \shortstack{13.959\\\footnotesize(0.027)}  & 8.1 \\
H$_2$O         & 187{,}541 & 13.445 & \shortstack{13.467\\\footnotesize(0.022)}  & \shortstack{13.437\\\footnotesize(0.008)}  & 7.8 \\
C$_6$H$_6$     & 110{,}699 & 10.394 & \shortstack{10.406\\\footnotesize(0.012)}  & \shortstack{10.400\\\footnotesize(0.006)}  & 4.0 \\
MoS$_2$ (SOC)  & 14{,}818  &  2.606 & \shortstack{2.605\\\footnotesize(0.001)}   & \shortstack{2.608\\\footnotesize(0.002)}   & 1.4 \\
Ag$_{55}^{3-}$ & 200{,}809 & ---    & 2.624                                     & 2.626                                      & 14  \\
\hline\hline
\end{tabular}
\caption{Validation of the Chebyshev-Jackson stochastic pseudobands (CJ-SPB) approach across systems of varying dimensionality, chemical character, and screening. For each system, we compare the $G_0W_0$ quasiparticle (QP) band gap from a fully deterministic calculation (no SPB) with results obtained with both the diagonalization-based SPB (diag-SPB) and the CJ-SPB approaches. The numbers in parentheses denote the diag-SPB and CJ-SPB errors in the QP band gap relative to the reference, deterministic calculation. The last column, the SPB-construction speedup, is the ratio of the time to diagonalize the KS Hamiltonian (required in the diag-SPB approach) to the time to directly obtain the SPBs through the CJ-SPB approach, excluding the time for the KS self-consistent calculation. The speedup is modest in many cases because the Hamiltonians are small enough (\textit{e.g.}, $N=14\,818$ for MoS$_2$) to allow an explicit validation against deterministic $G_0W_0$ calculations, and because we utilized a dense matrix-vector operation. All systems use $N_S=256$, $N_\xi=3$, and $k/N_S=10$ for the CJ-SPB approach, with roughly $1\%$ of the KS states in the protection window. For Ag$_{55}^{3-}$, the fully deterministic $G_0W_0$ gap is not reported, as converging the sum over unoccupied states without SPB is intractable at this size. Refer to Figure~\ref{fig4}\textbf{b} for detailed timings.}
\label{tbl1}
\end{table}



In summary, we have presented a diagonalization-free construction of stochastic pseudobands to accelerate MBPT calculations based on Chebyshev-Jackson expansions of the spectral projectors that enter the single-particle Green's function in the Lehmann representation. This method circumvents the conventional $\mathcal{O}(N^3)$ bottleneck associated with the full diagonalization of the KS Hamiltonian. Our CJ-based construction of SPBs scales as $\mathcal{O}(N^2)$ for dense Hamiltonians, \rev{and subquadratically with implicit matrix-vector products for semilocal KS Hamiltonians (Figure~\ref{fig4}\textbf{b})}. Given the reported $\mathcal{O}(N^{2.4})$ scaling of $GW$ calculations based on SPBs~\cite{altman2024mixed}, our approach removes the diagonalization bottleneck of previous SPB implementations, bringing previously intractable large-scale systems within reach. As with the diagonalization-based SPB formulation, CJ-SPB requires no changes to the $GW$ code, which simply uses the SPBs in place of KS eigenstates. The additional QP errors introduced by the CJ expansion are typically below 20\,meV, and the total CJ-SPB errors in relative QP energies are typically $\sim$30\,meV or less. Notably, this approximation is not limited to $GW$ calculations, and it can also accelerate other techniques that rely on sums over bands, such as the evaluation of RPA correlation energies~\cite{neuhauser2013expeditious,weinberg2024static,clary2025static}.

\section*{Acknowledgments}
This work was supported by the Center for Computational Study of Excited-State Phenomena in Energy Materials (C2SEPEM), funded by the U.S. Department of Energy (DOE), Office of Basic Energy Sciences (BES) under Contract No. DE-AC02-05CH11231 at the Lawrence Berkeley National Laboratory (LBL), as part of the Computational Materials Sciences Program. Further support for this work was provided by the U.S. Department of Energy, Office of Science, Basic Energy Sciences, under Award No. DE-SC0022247. This research used resources of the National Energy Research Scientific Computing Center (NERSC), a U.S. DOE Office of Science User Facility located at LBL, operated under Contract No. DE-AC02-05CH11231, and from the Texas Advanced Computing Center (TACC) at The University of Texas at Austin, funded by the National Science Foundation (NSF) award 1818253, through allocation DMR21077 for the development of algorithms. An award of computer time was provided by the INCITE program. Large-scale calculations used resources of the Oak Ridge Leadership Computing Facility at the Oak Ridge National Laboratory, which is supported by the U.S. DOE BES under Contract No. DE-AC05-00OR22725. This work also used computational resources sponsored by the Department of Energy's Office of Critical Minerals and Energy Efficiency and located at the National Laboratory of the Rockies. This work was authored in part by the National Laboratory of the Rockies, operated by the Alliance for Energy Innovation, LLC, for the U.S. Department of Energy (DOE) under Contract No. DE-AC36-08GO28308.

\section*{Data and Software Availability}
The computational details and parameters for all systems studied in this letter are provided in the Supporting Information. \rev{The CJ-SPB method is implemented in the ParaBands code of the BerkeleyGW software package and will be distributed with a future BerkeleyGW release. Until then, a standalone version of the CJ-SPB implementation is publicly available at \url{https://github.com/jornada-group/cjspb-standalone} and archived on Zenodo (\href{https://doi.org/10.5281/zenodo.24736632}{doi:10.5281/zenodo.24736632}). The code is distributed under the same license as BerkeleyGW.}

\section*{Support Information}
\rev{Supporting Information: Additional computational details, convergence analysis, memory requirements, and test system geometry.}

\printbibliography

\newpage
\subfile{SI}

\end{document}

%% file: macro.tex
\newcommand{\vecr}{\bm{\mathrm{r}}}
\newcommand{\vk}{\bm{\mathrm{k}}}
\newcommand{\vG}{\bm{\mathrm{G}}}
\newcommand{\vq}{\bm{\mathrm{q}}}

\newcommand{\meV}{\ifmmode\,\mathrm{meV}\else\unskip\thinspace meV\xspace\fi}

\newcommand{\prot}{\ensuremath{\mathcal{P}}}


\newcommand{\slice}[1]{\mathcal{#1}}

\def\dV{d^3\vr}
\newcommand{\snomath}[1]{_{\rm #1}}
\newcommand{\funcdrv}[2]{\frac{\delta #1}{\delta #2}}

\newcommand{\FHJ}[1]{\textcolor{red}{[FHJ:#1]}}
\newcommand{\rev}[1]{#1}

\newlength{\singlefig}
\setlength{\singlefig}{3.25in}
\newlength{\doublefig}
\setlength{\doublefig}{7.0in}

%% file: SI.tex
\doublespacing
\renewcommand{\thefigure}{S\arabic{figure}}  
\renewcommand{\theequation}{S\arabic{equation}}
\renewcommand{\thetable}{S\arabic{table}}
\maketitle

\section{Chebyshev-Jackson Expansion}
Chebyshev expansions with different kernels are widely used in computational physics~\cite{weisse2006kernel}.
A function defined on the $[-1, 1]$ domain can be approximated on a finite Chebyshev basis of order $k$ with a hard truncation (\textit{i.e.}, a Chebyshev-Dirichlet expansion).
However, the Chebyshev-Dirichlet expansion introduces oscillations (Gibbs phenomenon) that make the filter function negative in some spectral regions. Such negative regions can render estimators for the number of states in a slice, such as $\braket{x_{0,i}|\tilde{\xi}^S_i}$, inaccurate or even negative, in which case the spectral-weight rescaling of eq~9 in the main text becomes ill-defined. For this reason, we adopt the more commonly used Chebyshev-Jackson expansion, which makes the spectral filter function smooth and nonnegative.

Because the energies of the protected states lie outside the $[-1, 1]$ domain of validity of the Chebyshev expansion, their components get exponentially amplified with the order $k$ of the expansion, since $|T_j(x)|$ grows exponentially with $j$ for $|x|>1$. Hence, we follow the standard procedure of projecting out the protected states from the Chebyshev vectors $\ket{x_{j,i}}$ with the operator $\hat{Q}=\hat{I}-\sum_{n\in\prot}\ket{n}\bra{n}$. In exact arithmetic, one would only need to apply $\hat{Q}$ to the initial sampling vector $\ket{x_{0,i}}$, since $\hat{Q}$ commutes with $H_0'$. However, due to the finite precision of floating-point arithmetic, any residual contribution from the protected states in $\ket{x_{j,i}}$ grows exponentially with the Chebyshev order. Accordingly, we perform this projection at every step of the Chebyshev recurrence,
\begin{align}
\ket{x_{1,i}} &= \hat{Q} H_0' \ket{x_{0,i}}, \\
\ket{x_{j,i}} &= \hat{Q} \left[ 2 H_0' \ket{x_{j-1,i}} - \ket{x_{j-2,i}} \right], \qquad j\geq2.
    \label{eqn:CJexpansion}
\end{align}

In our tests, performing this projection at each iteration of the recurrence does not significantly affect performance. One could also avoid this projection altogether (apart from the first step) by rescaling $H_0$ over its full spectrum, including the protected states, and using a higher Chebyshev-Jackson expansion order $k$.

The Chebyshev and Jackson-kernel coefficients are given, respectively, by
\begin{subequations}
\label{eqn:CJcoeff}
\begin{equation}
c^S_j = \begin{cases}
  \frac{1}{\pi}\left[\arccos(a_S)-\arccos(b_S)\right], & j=0, \\
  \frac{2}{\pi}\left[\sin(j\arccos(a_S))-\sin(j\arccos(b_S))\right]/j, & j> 0,
\end{cases}
\end{equation}
\begin{equation}
g^k_j = \frac{(1-\frac{j}{k+2})\sin(\beta_k)\cos(j\beta_k)+\frac{1}{k+2}\cos(\beta_k)\sin(j\beta_k)}{\sin(\beta_k)},
\end{equation}
\end{subequations}
where $a_S<b_S$ are the lower and upper boundaries of the energy slice $S$ on the rescaled $[-1, 1]$ domain, respectively, and $\beta_k=\frac{\pi}{k+2}$.
The only dependence on $S$ is in the Chebyshev coefficients $c^S_j$.

\section{Properties of Chebyshev-Jackson Spectral Filters}
\label{sec:CJ-sum-rules}

In this section, we summarize the properties of Chebyshev-Jackson spectral filters that are relevant to the SPB construction. A more careful discussion can be found in ref~\cite{weisse2006kernel}.
Let $\{f_S\}_{S=1}^{N_S}$ denote the exact, nonoverlapping spectral filters on the rescaled spectral domain $[-1, 1]$. Since each exact filter is idempotent ($f_S^2=f_S$), the sums of the filters and of the squared filters coincide,
\begin{equation}
    \sum_{S=1}^{N_S} f_S(x)
    =
    \sum_{S=1}^{N_S} |f_S(x)|^2
    =
    \begin{cases}
        1, & x\in[-1, 1],\\
        0, & \text{otherwise}.
    \end{cases}
    \label{eqn:exact_step_function}
\end{equation}
We refer to the first and second equalities in eq~\ref{eqn:exact_step_function} as the linear and quadratic partitions of unity, respectively.

Let $\mathcal{C}_k$ denote either the Chebyshev-Dirichlet truncation or the Chebyshev-Jackson damped truncation of order $k$ (\textit{i.e.}, retaining the $k+1$ moments $j=0,\dots,k$), and define
\begin{equation}
    f_S^k(x) \equiv \mathcal{C}_k[f_S](x).
\end{equation}
The Chebyshev approximation is linear, and both the Dirichlet and Jackson kernels satisfy $g^k_0=1$. Consequently, the constant function is represented exactly, $\mathcal{C}_k[1]=1$, and hence
\begin{equation}
    \sum_{S=1}^{N_S} f_S^k(x)
    =
    \mathcal{C}_k\left[\sum_{S=1}^{N_S}f_S\right](x)
    =1,
    \qquad x\in[-1, 1].
    \label{eqn:Cheby_step_function}
\end{equation}
Equivalently, on the subspace orthogonal to the protected states, where the spectrum of the rescaled Hamiltonian $H_0'$ lies in $[-1, 1]$,
\begin{equation}
    \sum_{S=1}^{N_S}f_S^k(H_0')\hat{Q}=\hat{Q} .
\end{equation}
Thus, finite-order Chebyshev approximations preserve the linear partition of unity exactly, provided that the same truncation and kernel are used for every slice. However, the SPB construction relies on the quadratic partition of unity.

It is useful to distinguish two different linear integrals. Defining the Chebyshev weight
\begin{equation}
    w(x)=\frac{1}{\sqrt{1-x^2}},
\end{equation}
the condition $g^k_0=1$ gives the exact identity
\begin{equation}
    \int_{-1}^{1} f_S^k(x)w(x)\,dx
    =
    \int_{-1}^{1} f_S(x)w(x)\,dx ,
    \label{eqn:weighted-integral-preservation}
\end{equation}
which follows from the orthogonality of Chebyshev polynomials, $\int_{-1}^1 T_j(x)w(x)\,dx=\pi\delta_{j0}$, and the expansion $f_S^k(x) = \sum^k_{j=0} g^k_j c^S_j T_j(x)$ defined in the main manuscript.

The ordinary unweighted integral is not preserved exactly. For a slice whose boundaries are sufficiently far from $\pm1$,
\begin{equation}
    \int_{-1}^{1} f_S^k(x)\,dx
    \simeq
    g^k_1
    \int_{-1}^{1} f_S(x)\,dx ,
    \label{eqn:unweighted-area-rule}
\end{equation}
up to corrections localized near the ends of the full spectral interval. This result is clearer in the angular variable $\theta=\arccos x$, in which the Chebyshev expansion becomes a cosine series and the kernel acts as a convolution. Defining $F_S(\theta)\equiv f_S(\cos\theta)$, extended to an even, $2\pi$-periodic function, one has that
\begin{align}
F_S^k(\theta) &= \sum_{j=0}^k g_j^k c_j^S \cos(j\theta)
= \int_{-\pi}^{\pi} d\phi\, K_k(\theta-\phi) F_S(\phi), \\
K_k(\phi) &= \frac{1}{2\pi} \left[ g_0^k + 2\sum_{j=1}^k g_j^k \cos(j\phi) \right],
\end{align}
where $K_k$ is the even smoothing kernel (\textit{e.g.}, Dirichlet or Jackson), with $\int_{-\pi}^{\pi}K_k(\phi)\cos(j\phi)\,d\phi=g^k_j$. Since $dx=\sin\theta\,d\theta$, and since $F_S$ and $F^k_S$ are even, one has that
\begin{equation}
\int_{-1}^{1} f_S^k(x)\,dx = \frac{1}{2}\int_{-\pi}^{\pi} d\theta\,|\sin\theta|\,F_S^k(\theta)
= \int_{0}^{\pi} d\phi\, F_S(\phi)\, s_k(\phi),
\qquad
s_k(\phi)\equiv\int_{-\pi}^{\pi} d\theta\, K_k(\phi-\theta)\,|\sin\theta|.
\end{equation}
Because $K_k$ is even, the convolution of $\sin\theta$ with $K_k$ is $g^k_1\sin\phi$. Writing $|\sin\theta|=\sin\theta+2|\sin\theta|\,\Theta(-\theta)$ on $[-\pi,\pi]$, where $\Theta$ is the Heaviside step function, one obtains, for $0<\phi<\pi$,
\begin{equation}
s_k(\phi) = g^k_1\sin\phi + 2\int_{-\pi}^{0} d\theta\, K_k(\phi-\theta)\,|\sin\theta| .
\end{equation}
The last term only contributes when $\phi$ lies within the kernel width, $\approx\pi/k$ for the Jackson kernel, of $0$ or $\pi$. For a slice farther away, $s_k(\phi)\simeq g^k_1\sin\phi$ and eq~\ref{eqn:unweighted-area-rule} follows.

For the Dirichlet truncation, $g^k_1=1$. For the Jackson kernel,
\begin{equation}
    g^k_{1,\mathrm{J}}
    =
    \cos\beta_k = \cos\left(\frac{\pi}{k+2}\right),
    \qquad
    1-g^k_{1,\mathrm{J}}
    \simeq \frac{\pi^2}{2k^2}.
    \label{eqn:Jackson-g1}
\end{equation}
Thus, the error in the unweighted integral is only $\mathcal{O}(k^{-2})$. Moreover, because eq~\ref{eqn:Cheby_step_function} holds pointwise, the total area summed over all slices remains exact,
\begin{equation}
    \sum_S\int_{-1}^{1}f_S^k(x)\,dx
    =
    \int_{-1}^{1}dx
    =2.
\end{equation}
A finite $k$ can therefore redistribute the linear area among slices, but cannot change their total area.

The corresponding statement does not hold after squaring. Define
\begin{equation}
    Q_k(x)\equiv\sum_{S=1}^{N_S}|f_S^k(x)|^2,
    \qquad
    \delta_k(x)\equiv1-Q_k(x).
    \label{eqn:squaresumrule}
\end{equation}
For the Jackson kernel, positivity and eq~\ref{eqn:Cheby_step_function} imply $0\leq f_S^k(x)\leq1$, and hence
\begin{equation}
    Q_k(x)
    =
    \sum_S |f_S^k(x)|^2
    \leq
    \left(\sum_S f_S^k(x)\right)^2
    =1.
    \label{eqn:CJ-square-bound}
\end{equation}
Thus, the quadratic sum never exceeds unity, and the deficit $\delta_k(x)$ is nonnegative. Below, we show that it is nonzero and determine the rate at which it vanishes with $k$.

\begin{figure}[htbp]
    \centering
    \includegraphics[width=\textwidth]{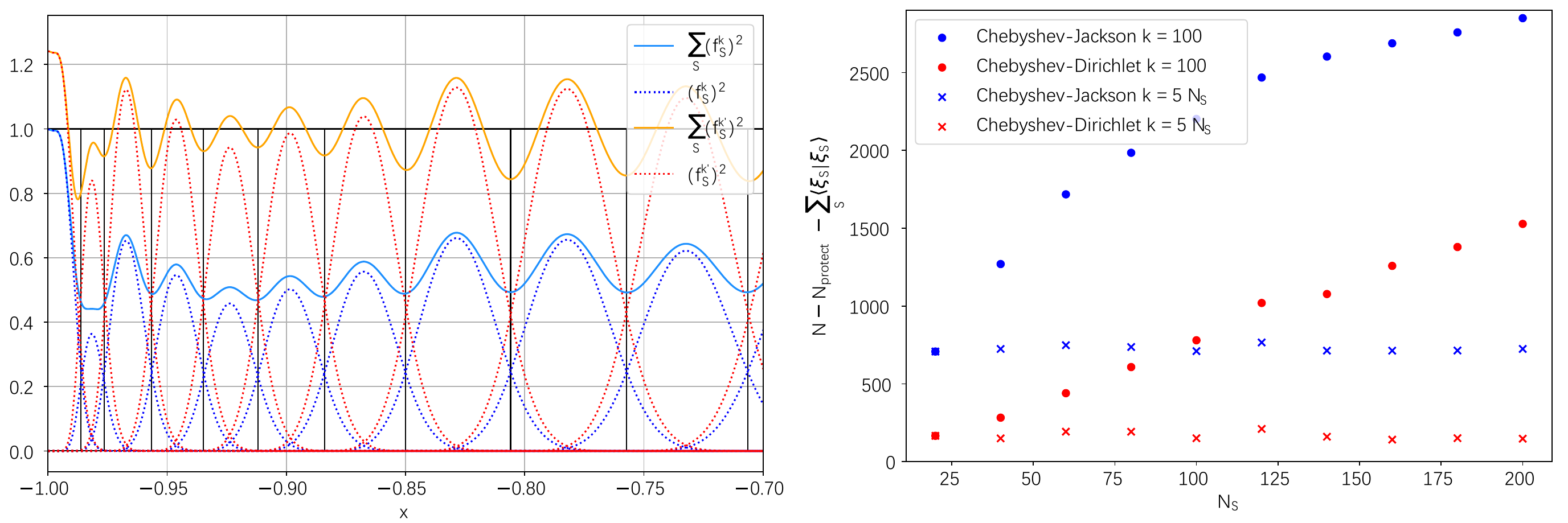}
    \caption{
    \label{SI-fig1:sum_rule}
    \textbf{Left}: Squared Chebyshev-Jackson spectral filters (dotted) and their
    sums (solid) before (blue) and after (red and orange, respectively) the
    spectral-weight rescaling of eq~9 in the main text. Rescaling restores the
    integrated spectral weight of each slice but does not impose the pointwise identity
    $\sum_S|f_S^k(x)|^2=1$. We use $N_S=20$ and $k=100$.
    \textbf{Right}: Deficit in the total spectral weight,
    $N-N_{\mathrm{protected}}-\sum_S\braket{\tilde{\xi}_S|\tilde{\xi}_S}$, at the $\Gamma$ point of ZnO,
    where $N-N_{\mathrm{protected}}=3883$ is the exact value. At fixed $k=100$, the deficit
    increases with $N_S$ for both the Chebyshev-Dirichlet and
    Chebyshev-Jackson approximations. Choosing $k=5N_S$ keeps
    $N_S/k$ fixed and yields an approximately
    $N_S$-independent deficit. The Jackson deficit is larger at
    equal $k$ because the Jackson kernel also damps the retained
    nonzero Chebyshev modes.
    }
\end{figure}

To understand why the quadratic partition of unity is not preserved, it is useful to distinguish the Chebyshev-weighted norm from the ordinary unweighted norm. We write the exact and finite-order filters as
\begin{equation}
f_S(x)=\sum_{m=0}^{\infty}c^S_m T_m(x), \qquad f_S^k(x)=\sum_{m=0}^{\infty} g^k_m c^S_m T_m(x), \label{eqn:slice-Chebyshev-expansions} \end{equation}
where $c^S_m$ are the exact Chebyshev coefficients of slice $S$, and the truncation is included by setting \begin{equation} g^k_m=0, \qquad m> k. \end{equation} For both the Dirichlet and Jackson approximations, $g^k_0=1$ and $|g^k_m|\leq1$. We first consider the Chebyshev-weighted square integral,
\begin{equation} \left\|f_S\right\|_w^2 \equiv \int_{-1}^{1}|f_S(x)|^2 \frac{dx}{\sqrt{1-x^2}} . \label{eqn:weighted-slice-norm} \end{equation}
Using the orthogonality of the Chebyshev polynomials, Parseval's identity gives
\begin{equation}
\left\|f_S^k\right\|_w^2 = \pi |c^S_0|^2 + \frac{\pi}{2} \sum_{m=1}^{\infty} \left|g^k_m\right|^2 |c^S_m|^2 .
\label{eqn:weighted-Parseval-approximant} \end{equation}
For the exact filter,
\begin{equation}
\left\|f_S\right\|_w^2 = \pi |c^S_0|^2 + \frac{\pi}{2} \sum_{m=1}^{\infty}|c^S_m|^2 .
\label{eqn:weighted-Parseval-exact} \end{equation}
Subtracting the two equations gives the exact weighted-norm deficit
\begin{equation}
\begin{split}
d_{S,w}^{(k)} &\equiv \left\|f_S\right\|_w^2 - \left\|f_S^k\right\|_w^2 \\ &= \frac{\pi}{2} \sum_{m=1}^{\infty} \left[ 1-\left|g^k_m\right|^2 \right] |c^S_m|^2 \geq0 .
\end{split}
\label{eqn:weighted-L2-deficit}
\end{equation}
This equation makes the distinction between the linear and quadratic partitions of unity explicit. The weighted linear integral depends only on the zeroth Chebyshev coefficient, which is preserved because $g^k_0=1$; the unweighted linear integral of eq~\ref{eqn:unweighted-area-rule} involves all even-$m$ coefficients through $\int_{-1}^1 T_m(x)\,dx=2/(1-m^2)$, which is why it is preserved only to $\mathcal{O}(k^{-2})$. The squared norm depends on every Chebyshev coefficient, including the nonzero modes that are modified by damping and truncation. Therefore, $g^k_0=1$ does not imply preservation of the squared norm. The SPB quantity of interest involves the ordinary, unweighted square integral,
\begin{equation}
d_S^{(k)} \equiv \int_{-1}^{1} \left[ |f_S(x)|^2-|f_S^k(x)|^2 \right]dx .
\label{eqn:unweighted-single-slice-deficit}
\end{equation}

Because the Chebyshev polynomials are not orthogonal under the measure $dx$, eq~\ref{eqn:unweighted-single-slice-deficit} does not follow directly from Parseval's identity. Instead, for a sufficiently well-resolved slice
\begin{equation}
S=[\varepsilon_{S,-},\varepsilon_{S,+}],
\end{equation}
the error is localized near the two boundaries of the slice. In the large-$k$ limit, this gives
\begin{equation} d_S^{(k)}
\simeq \frac{\kappa}{\pi k} \left[ \sqrt{1-\varepsilon_{S,-}^2} + \sqrt{1-\varepsilon_{S,+}^2} \right],
\label{eqn:single-slice-L2-deficit}
\end{equation}
where $\kappa=\int_0^\infty [1-g(s)^2]\,s^{-2}\,ds$ is a kernel-dependent constant, and $g(s)$ is the large-$k$ limit of $g^k_{sk}$. For the Dirichlet kernel, $g(s)=1$ for $s<1$, while for the Jackson kernel, $g(s)=(1-s)\cos(\pi s)+\sin(\pi s)/\pi$; in both cases, $g(s)=0$ for $s>1$. This gives
\begin{equation}
\kappa_{\mathrm{D}}=1, \qquad \kappa_{\mathrm{J}}\simeq5.39 . \label{eqn:kappa-values}
\end{equation}
Thus, both approximations lose square-integral weight as $\mathcal{O}(k^{-1})$. At the same polynomial order, the Jackson approximation has the larger deficit because it damps the retained nonzero Chebyshev modes in addition to truncating the expansion. This is the cost of obtaining a positive and nonoscillatory smoothing kernel; it is not a violation of the linear partition of unity. These asymptotic constants are consistent with Figure~\ref{SI-fig1:sum_rule} (right): at $k=5N_S$, the Jackson and Dirichlet deficits are $\approx720$ and $\approx150$ states, respectively, a ratio of $\approx4.8$, close to $\kappa_{\mathrm{J}}/\kappa_{\mathrm{D}}\approx5.4$.

We next consider a complete partition of $[-1, 1]$ into $N_S$ slices, with boundaries
\begin{equation}
-1=\varepsilon_0 < \varepsilon_1 < \cdots < \varepsilon_{N_S}=1 .
\label{eqn:slice-boundaries}
\end{equation}
Since the exact filters obey
\begin{equation}
\sum_S |f_S(x)|^2=1,
\end{equation}
the total integrated deficit in the quadratic partition of unity can be written as
\begin{equation}
\begin{split}
    \Delta_2(k,N_S) &\equiv \int_{-1}^{1} \left[ 1-\sum_S|f_S^k(x)|^2 \right]dx \\ &= \sum_S d_S^{(k)}.
\end{split} \label{eqn:total-square-deficit-definition}
\end{equation}
Each internal boundary $\varepsilon_j$ belongs to two neighboring slices and therefore contributes twice to the sum. The two outer boundaries, $\varepsilon_0=-1$ and $\varepsilon_{N_S}=1$, give no leading-order contribution because $\sqrt{1-\varepsilon_j^2}=0$ at $x=\pm1$. Consequently, eq~\ref{eqn:single-slice-L2-deficit} gives
\begin{equation}
\Delta_2(k,N_S) \simeq \frac{2\kappa}{\pi k} \sum_{j=1}^{N_S-1} \sqrt{1-\varepsilon_j^2}.
\label{eqn:total-L2-deficit}
\end{equation}
The sum in eq~\ref{eqn:total-L2-deficit} grows linearly with $N_S$ whenever the number of internal boundaries at each scale of $\sqrt{1-\varepsilon_j^2}$ grows in proportion to $N_S$. This holds for uniform slicing, for which the terms are $\mathcal{O}(N_S)$ in number and $\mathcal{O}(1)$ in typical magnitude. It also holds for the geometric slicing used here (Section~\ref{sec:slicing}): even though most boundaries then lie close to $x=-1$ and carry $\sqrt{1-\varepsilon_j^2}\ll1$, refining a geometric partition over a fixed spectral range adds boundaries in proportion at every scale. Under this assumption,
\begin{equation}
\Delta_2(k,N_S) = \mathcal{O}\left(\frac{N_S}{k}\right).
\label{eqn:NS-over-k-scaling}
\end{equation}
Therefore, keeping $k/N_S$ approximately constant is expected to keep the integrated deficit approximately constant. This provides a qualitative explanation for the numerical observation in Figure~\ref{SI-fig1:sum_rule} -- namely, that the deficit increases with $N_S$ when $k$ is fixed, whereas choosing $k=5N_S$ produces a much weaker dependence on $N_S$. Equation~\ref{eqn:NS-over-k-scaling} should be interpreted as an asymptotic scaling argument, rather than as an exact prediction for the SPB trace.

In practice, the quantity $\sum_S\braket{\tilde{\xi}_S|\tilde{\xi}_S}$ samples the filters at the actual eigenvalues of the Hamiltonian and is therefore weighted by its density of states. The prefactor and detailed $N_S$ dependence can consequently differ from the uniform-$dx$ argument above.

\section{Energy Slicing}
\label{sec:slicing}
Following the diag-SPB approach~\cite{altman2024mixed}, we choose the energy slices such that the ratio $\mathcal{F}=\Delta E_S/\bar{E}_S$ is the same for all slices, where $\Delta E_S$ is the width of slice $S$ and $\bar{E}_S$ is its average energy measured from the Fermi level. For a given $N_S$, $\mathcal{F}$ is fixed by the energy range spanned by the slices. The slice boundaries therefore form a geometric progression, and slices closer to the protection window are narrower than those at high energies. This choice makes the contribution of each slice to the error in the polarizability roughly uniform; we refer the reader to ref~\cite{altman2024mixed} for the full derivation. In practice, the first few slices contain fewer than $\sim$10 KS states, while the last and widest slices can contain tens to hundreds of thousands of states, each represented by only $N_\xi=2$ or 3 SPBs.

\section{Improving the Accuracy of Low-Energy Stochastic Pseudobands}
\begin{figure}[h]
\centering
\includegraphics[width=1\textwidth]{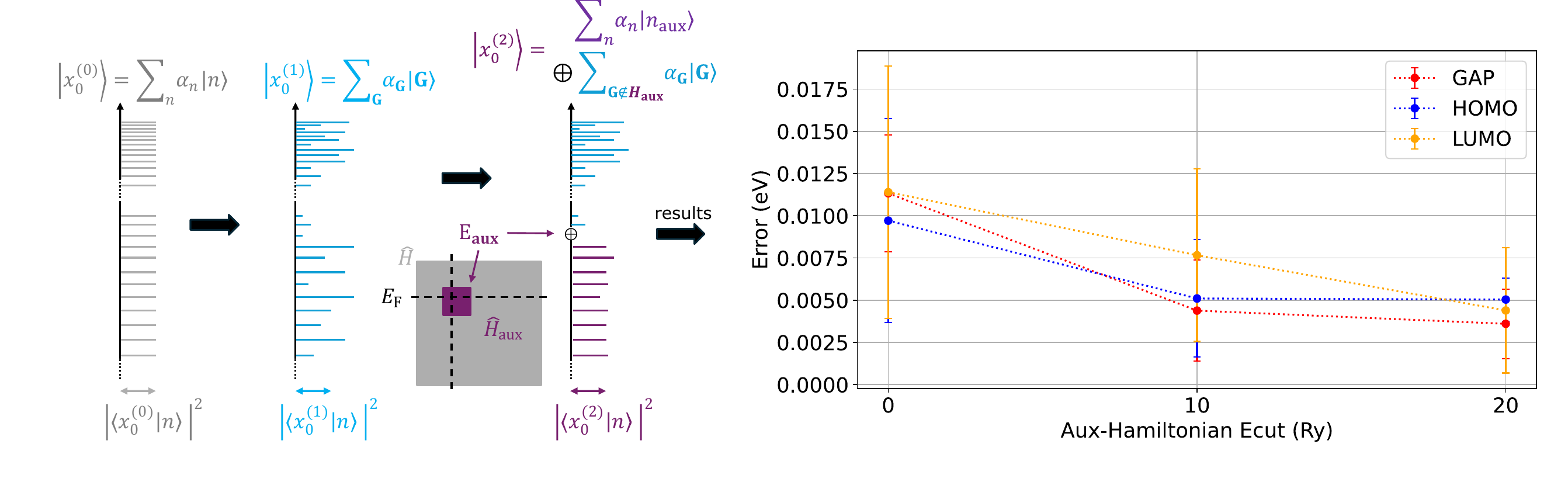}
\caption{\label{SI-fig2:auxH} Auxiliary-Hamiltonian approach to construct sampling vectors $\ket{x_0}$ that are nearly uniform on the low-energy KS states. \textbf{Left}: gray, ideal sampling vector $\ket{x^{(0)}_0}$, uniform on the KS eigenbasis; blue, sampling vector $\ket{x^{(1)}_0}$ constructed on the plane-wave basis, which is nonuniform on the KS eigenbasis; purple, hybrid sampling vector $\ket{x^{(2)}_0}$ constructed from all eigenstates of $H_{\rm aux}$ and the remaining plane waves (eq~\ref{eqn:x0hybrid}). The bars at the bottom indicate $|\braket{x_0|n}|^2$ for each KS state. \textbf{Right}: Errors in the HOMO and LUMO energies and in the HOMO-LUMO gap (GAP) of benzene as a function of the cutoff of the auxiliary Hamiltonian; a cutoff of 0\,Ry corresponds to plane-wave sampling vectors without employing any vectors from the auxiliary Hamiltonian. Error bars are computed over five stochastic realizations.}
\end{figure}

Our numerical experiments show that the overall CJ-SPB approach typically yields QP energies within $\sim$30\,meV of the fully deterministic reference, and that the CJ construction, relative to diag-SPB, typically introduces only a small, sub-20\,meV error that remains systematically controllable. However, for some systems, especially molecules, pushing this additional CJ error well below 20\,meV can be more computationally demanding. In this section, we discuss the origin of this residual error and strategies to reduce it beyond simply tightening the convergence parameters $\{N_{\xi}, N_S, k\}$. We found these strategies to be of little practical benefit for most systems, and hence we do not employ them in the main text.

The key observation is that errors in the low-energy part of the Green's function (closer to the Fermi energy) typically yield larger errors in QP properties. Hence, it is most important that the SPBs associated with \emph{low-energy} slices are accurate, \textit{i.e.}, that they have a nearly uniform band composition. Ideally, the sampling vectors $\ket{x_{0,i}}$ should be initialized \textit{uniformly} on the KS eigenbasis, $|\braket{x_{0,i}|n}|^2=1$ for all $n$. This choice accelerates the convergence of the stochastic resolution of the identity, since the diagonal entries of the approximate subspace projectors are then exactly 1, and it is the choice made in diag-SPB~\cite{altman2024mixed}.
However, since we wish to avoid computing the KS eigenstates $\{\ket{n}\}$ by exact diagonalization, in practice we construct each sampling vector directly as a random-phase combination of plane waves, $\ket{x_{0,i}}= \sum_{\vG} \alpha_{i\vG}\ket{\vG}$, where $\alpha_{i\vG}$ are random phases. This choice still reproduces the stochastic resolution of the identity as $N_\xi\to\infty$, since random-phase vectors in any complete orthonormal basis do so. However, in practice we use only $N_\xi=2$ or 3, and the diagonal entries $|\braket{x_{0,i}|n}|^2$ then fluctuate around 1 instead of being exactly 1, introducing additional stochastic errors in the low-energy slices.

The simplest solution is to increase $N_\xi$, but this increases the number of SPBs and hence the cost of all subsequent MBPT calculations, so it is preferable to improve the quality of the low-energy SPBs directly. We considered three strategies to do so without significantly increasing the computational cost. The first two obtain explicit KS eigenstates for the lowest-energy part of the spectrum, while the third improves the sampling vectors themselves.

The first and most direct approach is to compute more low-energy KS states with the iterative eigensolver of the DFT code. These additional states need not be added to the protection window: they can be compressed into SPBs with the diag-SPB scheme (eq~4 in the main text), with CJ-SPB used only for the remaining higher-energy slices, so the cost of the subsequent MBPT calculation does not increase. This approach is straightforward, but it raises the cost of the DFT calculation, and iterative eigensolvers in practical DFT codes often become slow and/or unstable when a sizable fraction (more than $\sim$5--10\%) of the eigenspace is requested (\textit{e.g.}, due to loss of linear independence among the eigenvectors or failures in the Cholesky decomposition).

The second approach is to obtain additional KS states on the fly with a spectrum-slicing eigensolver~\cite{schofield2012spectrum}, performing a subspace diagonalization within the filtered low-energy region. We found that, in practice, this does not significantly increase the computational cost, since the CJ expansion is already available, but it is more involved to implement (\textit{e.g.}, one needs to avoid double-counting or missing eigenstates across neighboring spectral windows).

The third approach is to construct sampling vectors that are nearly uniform on the low-energy KS states. To do so, we introduce an auxiliary Hamiltonian $H_{\rm aux}$ that approximately captures the low-energy physics. In a plane-wave basis, we take $H_{\rm aux}$ as the block of $H_0$ spanned by the plane waves below a much smaller energy cutoff, typically only 10 or 20\,Ry. We fully diagonalize $H_{\rm aux}$, $H_{\rm aux}\ket{n_{\rm{aux}}}=\epsilon_{n,\rm{aux}}\ket{n_{\rm{aux}}}$, and construct each sampling vector from random-phase combinations of all eigenstates of $H_{\rm aux}$ and of the remaining plane waves outside the auxiliary basis,
\begin{equation}
    \ket{x_{0,i}}=\sum_{n=1}^{N_{\rm aux}}\alpha_{in}\ket{n_{\rm{aux}}} + \sum_{\vG \notin {\rm aux}}\alpha_{i\vG}\ket{\vG},
    \label{eqn:x0hybrid}
\end{equation}
where $N_{\rm aux}$ is the dimension of $H_{\rm aux}$. Since the eigenstates of $H_{\rm aux}$ span the same subspace as the low-cutoff plane waves, eq~\ref{eqn:x0hybrid} still expands $\ket{x_{0,i}}$ in a complete orthonormal basis, while the low-energy KS states, which are well approximated by eigenstates of $H_{\rm aux}$, are sampled nearly uniformly (Figure~\ref{SI-fig2:auxH}, left).

Figure~\ref{SI-fig2:auxH} (right) illustrates the effect of this auxiliary-Hamiltonian approach on the errors in the highest occupied molecular orbital (HOMO) and lowest unoccupied molecular orbital (LUMO) energies, and in the HOMO-LUMO gap of benzene, with a wavefunction cutoff of 50\,Ry, $N_S=1024$, $k=10\,240$, and $N_\xi=2$, averaged over five stochastic realizations. Increasing the cutoff of $H_{\rm aux}$ from 0 (\textit{i.e.}, plane-wave sampling vectors) to 20\,Ry reduces these errors from $\sim$10 to $\sim$4--5\,meV, a marginal improvement in absolute terms.

Among the systems we studied, benzene is the only one for which we observed a noticeable improvement, and even there the procedure reduces the errors in the QP energies by only $\sim5$\,meV. Hence, we construct the sampling vectors directly on the plane-wave basis in all calculations in the main text. Still, an auxiliary Hamiltonian may be more useful when performing CJ-SPB calculations in other basis sets. Plane waves are good approximations to the high-energy KS eigenstates, so plane-wave sampling vectors are already nearly uniform at high energies. This is not necessarily the case for other basis sets such as atomic orbitals or real-space grids.

\section{Convergence with $N_\xi$}
\begin{figure}[h]
\centering
\includegraphics[width=0.6\textwidth]{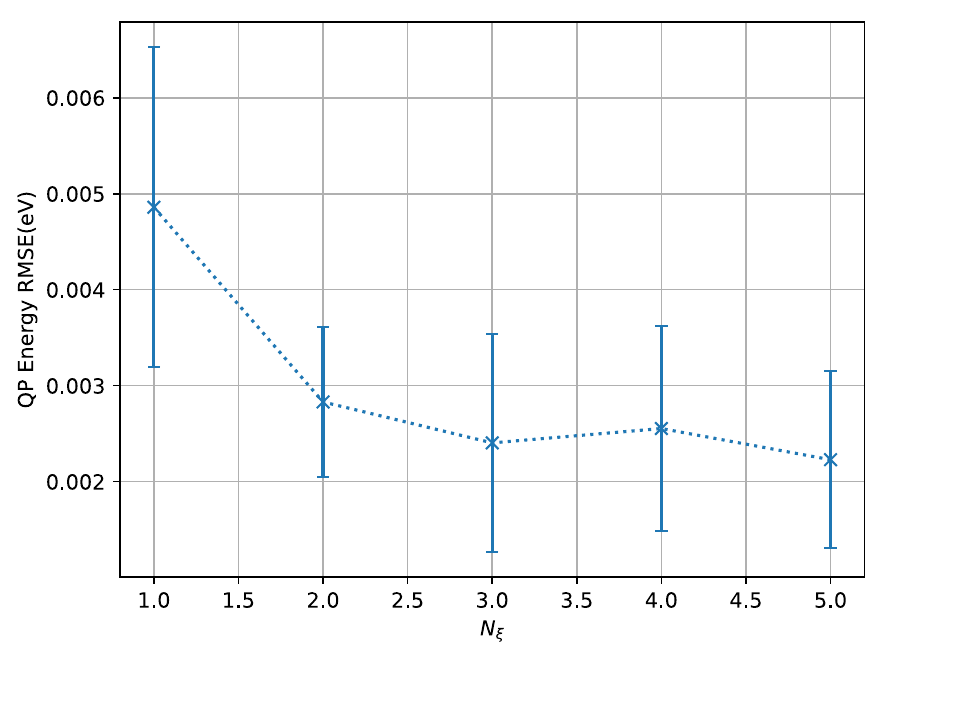}
\caption{\label{SI-fig2:Nxiconvergence} Convergence of the RMSE of relative QP energies in ZnO with the number of SPBs per slice, $N_\xi$. Error bars are computed over ten stochastic realizations. We use $N_S=256$, $k/N_S=10$, and employ 70 protected states.}
\end{figure}

The stochastic resolution of the identity states that
\begin{equation}
    \label{eqn:StochasticResolutionIdentity}
    \lim_{N_\xi\to\infty}\sum^{N_\xi}_{i=1}\ket{\xi^S_i}\bra{\xi^S_i} = \hat{P}_S,
\end{equation}
where $\hat{P}_S=\sum_{n\in S}\ket{n}\bra{n}$ is the projector onto slice $S$. In diag-SPB, each SPB has norm $\braket{\xi^S_i|\xi^S_i}=\dim(S)/N_\xi$ exactly; in CJ-SPB, the spectral-weight rescaling (eq~9 in the main text) imposes $\braket{\xi^S_i|\xi^S_i}=n_S/N_\xi$, where $n_S$ estimates $\dim(S)$.
In practice, with well-sampled stochastic vectors $\ket{x_{0,i}}$, MBPT quantities converge quickly with $N_\xi$, and $N_\xi=2$ or 3 usually suffices to converge QP energies (see Figure~\ref{SI-fig2:Nxiconvergence} for ZnO).

\section{CJ-SPB in the Dielectric Function vs.\ the Self-Energy}
In the $G_0W_0$ workflow, we apply the CJ-SPB approximation in the construction of both (1) the noninteracting polarizability $\chi_0$, and hence $\epsilon^{-1}$ within the RPA, and (2) the noninteracting Green's function $G_0$ that enters the self-energy $\Sigma$. To assess the error from each step separately, in Table~\ref{tab:eps_vs_sig} we apply an aggressive CJ-SPB compression, with $N_S=32$, $N_\xi=2$, and $k/N_S=10$, only in the \textit{epsilon} or only in the \textit{sigma} calculation in \textit{BerkeleyGW}, while treating the other step deterministically. We continue to test on the numerically challenging ZnO. CJ-SPB yields errors below 20\,meV in both cases. The \textit{sigma} calculation is more sensitive to the error introduced by CJ-SPB, as was also observed for diag-SPB~\cite{altman2024mixed}. Relatedly, ref~\cite{altman2024mixed} found that, while SPBs can also be used to compress the valence states in \textit{epsilon} calculations, this is not advisable for \textit{sigma} calculations unless one deals with thousands of valence bands.

\begin{table}[h!]
\centering
\renewcommand{\arraystretch}{1.3}
\setlength{\tabcolsep}{18pt} 
\caption{Errors in the QP band gap and RMSE of relative QP energies when applying CJ-SPB ($N_S=32$, $N_\xi=2$) only in the \textit{sigma} (left column) or only in the \textit{epsilon} (right column) calculation. Errors are defined with respect to the fully deterministic calculation.}
\label{tab:eps_vs_sig}
\begin{tabular}{lcc}
\hline \hline
 & $\epsilon^{-1}_{\text{det}}\,,\, \Sigma_{\text{CJ-SPB}}$ & $\epsilon^{-1}_{\text{CJ-SPB}}\,,\, \Sigma_{\text{det}}$ \\
\hline
Band gap error (meV) & 9.4 & 4.6 \\
QP energy RMSE (meV) & 14.1 & 3.5 \\
\hline \hline
\end{tabular}
\end{table}

\rev{\section{Memory Requirements}
A full diagonalization of the KS Hamiltonian with a parallel eigensolver such as ScaLAPACK or ELPA, necessary in the original diag-SPB approach, requires storing the Hamiltonian, the full $N\times N$ eigenvector matrix, and a workspace buffer. For a typical eigensolver based on the method of multiple relatively robust representations, such as ScaLAPACK's \texttt{PZHEEVR} driver, the workspace requires the equivalent of between $N^2$ and $2N^2$ complex numbers, depending on whether the work array is allocated with the minimum or the optimal size. This amounts to a total of $3N^2$ to $5N^2$ complex numbers, the upper end applying when a copy of the input matrix must be preserved, since the driver overwrites it. In addition, each MPI rank allocates work arrays whose size scales linearly with $N$ and that are replicated across ranks rather than distributed. For sufficiently large problems, these can incur a nontrivial memory cost: for $N = 10^{7}$, these local $\mathcal{O}(N)$ arrays alone require on the order of 1~GB per rank.}

\rev{In the CJ-SPB approach with a dense matvec, we store only the Hamiltonian ($N^2$ complex numbers), the $\mathcal{O}[(N_S N_\xi + N_\mathcal{P})N]$ coefficients of the SPBs and protected states, and the last three Chebyshev recurrence vectors for each sampling vector. We accumulate the contribution of each Chebyshev vector to all SPBs on the fly. Hence, the dense CJ-SPB construction reduces the memory by a factor of three to five relative to diag-SPB. With an implicit matvec, as in plane-wave DFT codes, or with a sparse Hamiltonian, as in real-space codes, the Hamiltonian is not stored, and the memory is dominated by the $\mathcal{O}[(N_S N_\xi + N_\mathcal{P})N]$ term. Because $N_\mathcal{P}$ is only about 1\% of the $N$ KS states in our calculations, this term is about two orders of magnitude smaller than the storage of the Hamiltonian, and it scales linearly with $N$ for a fixed protection window.}

\section{Computational Details}
\rev{We perform the DFT calculations with Quantum ESPRESSO~\cite{giannozzi2017advanced} using the Perdew-Burke-Ernzerhof functional~\cite{perdew1996generalized} and SG15 optimized norm-conserving Vanderbilt (ONCV) pseudopotentials~\cite{schlipf2015optimization,scherpelz2016implementation}, and the $G_0W_0$ calculations with BerkeleyGW~\cite{deslippe2012berkeleygw} using the Hybertsen-Louie generalized plasmon-pole model (HL-PPM)~\cite{hybertsen1986electron}. Table~\ref{tab:compdetails} summarizes the parameters for each system. For the CJ-SPB calculations in Table~1 of the main text, we use $N_S=256$, $N_\xi=3$, and $k/N_S=10$, with roughly 1\% of the KS states in the protection window. For the ZnO convergence tests (Figures~3b and 4a of the main text), we use 70 states in the protection window and $N_\xi=3$. For ZnO, we use the wurtzite structure (space group $P6_3mc$) with a four-atom hexagonal cell, lattice parameters $a = 3.2500$~\AA{} and $c = 5.2058$~\AA{}, and internal parameter $u = 0.382$, which is the length of the Zn--O bond along the $c$ axis in units of $c$. In fractional coordinates, the Zn atoms sit at $(\tfrac13,\tfrac23,0)$ and $(\tfrac23,\tfrac13,\tfrac12)$, and the O atoms at $(\tfrac13,\tfrac23,u)$ and $(\tfrac23,\tfrac13,\tfrac12+u)$. The SG15 Zn pseudopotential treats the $3s$, $3p$, and $3d$ semicore states as valence states ($3s^2 3p^6 3d^{10} 4s^2$, 20 valence electrons). In all calculations, we obtain the QP energies by linearizing the self-energy (\texttt{eqp1} in BerkeleyGW). The full self-consistent charge density is used for parametrizing the HL-PPM. With the parameters in Table~\ref{tab:compdetails}, the fully deterministic $G_0W_0$@PBE band gap of ZnO at $\Gamma$ is 2.795~eV. Averaged over independent stochastic realizations, CJ-SPB ($N_S = 256$, $N_\xi = 3$, $k/N_S = 10$) yields $2.793 \pm 0.006$~eV (seven realizations) and diag-SPB ($N_S = 256$, $N_\xi = 3$) yields $2.794 \pm 0.007$~eV (six realizations), where the uncertainties are sample standard deviations. These values are not converged with respect to the $\vk$-point sampling or the cutoff energies and are not intended as predictions of the absolute gap of ZnO, which is sensitive to the plasmon-pole model, the linearization of the QP equation, and the pseudopotential~\cite{stankovski2011g,friedrich2011band,rangel2020reproducibility}.}

\begin{table}[h!]
\centering
\renewcommand{\arraystretch}{1.3}
\caption{Computational parameters: wavefunction cutoff $E^{\psi}_{\rm cut}$, $\vk$-point grid, dielectric cutoff $E^{\epsilon}_{\rm cut}$, number of bands $N_{\rm b}$ in the fully deterministic calculation, and number of states $N_{\prot}$ in the protection window.}
\label{tab:compdetails}
\begin{tabular}{lccccc}
\hline \hline
System & $E^{\psi}_{\rm cut}$ (Ry) & $\vk$-grid & $E^{\epsilon}_{\rm cut}$ (Ry) & $N_{\rm b}$ (det.) & $N_{\prot}$ \\
\hline
ZnO             & 200 & $4\times4\times4$ & 200 & 15k & 70 \\
C$_2$H$_2$      & 50 & $\Gamma$ & 50 & 200k & 200 \\
H$_2$O          & 50 & $\Gamma$ & 50 & 188k & 150 \\
C$_6$H$_6$      & 50 & $\Gamma$ & 50 & 111k & 400 \\
MoS$_2$ (SOC)   & 200 & $12\times12\times1$ & 200 & 14k & 70 \\
Ag$_{55}^{3-}$  & 30 & $\Gamma$ & 30 & 201k & 700 \\
Ag$_{146}$Pt    & 70 & $\Gamma$ & 70 & 176k & --  \\
\hline \hline
\end{tabular}
\end{table}